\documentclass[letterpaper]{article}

\usepackage[T1]{fontenc}

\usepackage{geometry}
\usepackage{setspace}
\usepackage{booktabs}
\usepackage{amsmath}
\usepackage{amssymb}
\usepackage{bm}
\usepackage{algorithm}
\usepackage{algpseudocode}
\usepackage{bm}
\usepackage{multirow}
\usepackage{longtable}
\usepackage{enumitem}

\newcommand{\bu}{\mathbf{u}}

\newcommand{\bS}{\boldsymbol{S}}
\newcommand{\bM}{\boldsymbol{M}}
\newcommand{\bI}{\boldsymbol{I}}

\newcommand{\scx}{{\bm{x}}}

\newcommand{\scdens}{{\varphi}}
\newcommand{\scidx}{{\gamma}}

\newcommand{\scinterval}{{\mathcal{J}}}

\newcommand{\scDelta}{{\Lambda_{\chi}}}
\newcommand{\sceps}{{\gamma_{b}}}

\newcommand{\sccoef}{{\vartheta_{\chi}}}
\newcommand{\scrigid}{{\mathrm{R}}}

\usepackage[style = chem-acs, articletitle=true]{biblatex}
\usepackage{graphicx}
\usepackage{float}
\newfloat{scheme}{htbp}{los}
\floatname{scheme}{Scheme}
\floatname{chart}{Chart}
\newfloat{graph}{htbp}{loh}

\usepackage{chemformula} 
\usepackage[version = 4]{mhchem} 

\newcommand{\hzj}[1]{\textcolor{black}{#1}}
\newcommand{\lc}[1]{#1}
\newcommand{\newlc}[1]{{\color{black}#1}}
\usepackage{authblk}
\author[1,\textit{$^{\dag}$}]{Chang Liu}\author[2,3,\textit{$^{\dag}$}]{Zhijuan He}
\author[1,*]{Qiuqi Li}
\author[4,3,*]{Kai Jiang}

\affil[1]{School of Mathematics, Hunan University, Changsha 410082, China}
\affil[2]{School of Mathematics and Statistics, Hunan University of Science and Technology, Xiangtan, 411201, China}
\affil[3]{
Hunan Key Laboratory for Computation and
Simulation in Science and Engineering, Xiangtan University, Xiangtan, Hunan 411105,
China}
\affil[4]{Wuhan Institute for Math \& AI, Wuhan University, Wuhan 430072, China}

\affil[*]{Email:\,kaijiang@whu.edu.cn,\,  qli28@hnu.edu.cn}

\affil[$\dag$]{These authors contributed equally to this work}

\title{Data-Driven Adaptive Multi-Fidelity Free Energy Modeling for Polymeric Phase Diagram Prediction}

\usepackage{diagbox,makecell,mathrsfs,xcolor}

\usepackage[hidelinks,hypertexnames=false]{hyperref}
\makeatletter
\let\SIauthors\@author
\makeatother
\begin{document}\maketitle

\begin{abstract}
Phase diagrams provide essential guidance for the design and optimization of ordered materials. Self-consistent field theory (SCFT) offers an accurate free energy functional for characterizing the equilibrium phase behavior of inhomogeneous polymer systems. However, constructing phase diagrams through exhaustive SCFT calculations requires evaluating the free energies of multiple candidate phases over the entire parameter space, resulting in substantial computational costs, especially for complex molecular architectures. To address this challenge, we propose an adaptive multi-fidelity Kriging (AMFK) framework that combines global generalized polynomial chaos (gPC) surrogate models with adaptive SCFT sampling and local multi-fidelity corrections within sensitive parameter subregions selected manually according to prescribed criteria. Phase diagrams consistent with uniform grid SCFT results are obtained using $14.81\%$ of the reference calculations for flexible AB diblock copolymers and $18.34\%$ for T-shaped liquid crystalline molecules, with the latter including $34$ additional SCFT calculations for local boundary correction after AMFK termination. Comparative studies further demonstrate that the proposed framework, which combines manual identification of sensitive parameter subregions, adaptive sampling, and local surrogate model updates, improves phase diagram prediction accuracy compared with conventional surrogate modeling and sampling approaches.
This framework provides an efficient and extensible strategy for accelerating phase diagram construction in complex soft matter.

\end{abstract}

\section{Introduction}

Phase diagrams describe the stable phases and phase transitions of a system under varying conditions such as temperature, pressure, and composition. 
For polymer systems, phase diagrams reveal the effects of molecular topology, composition, and interaction parameters on ordered phases, providing an essential tool for polymer materials design~\cite{lyu2020liquid,mortimer2006electrochromic}.
Polymer phase diagrams are commonly constructed through either experimental investigations~\cite{bates1994fluctuations,liu2011two,tschierske2013development,zhang2020rapid} or theoretical calculations~\cite{sun2017molecular,peroukidis2012entropy,bates2011computer,liang2015efficient,liu2018archimedean,matsen2002standard, chen2012pishaped,fayaztorshizi2021coarse, sun2017formation,bates2009dissipative,matsen2012effect,fredrickson2006equilibrium,he2024theory}. Experimental construction generally requires the synthesis and characterization of numerous samples, making the process time-consuming and costly. Consequently, theoretical approaches have become an important means for efficiently exploring polymer phase behavior and constructing phase diagrams. 

Commonly used theoretical methods for studying polymer systems include molecular dynamics simulation~\cite{sun2017molecular}, Monte Carlo simulation~\cite{peroukidis2012entropy}, dissipative particle dynamics simulation~\cite{bates2011computer}, and self-consistent field theory (SCFT)~\cite{fredrickson2006equilibrium}. 
Among these methods, SCFT describes the equilibrium thermodynamic behavior of inhomogeneous polymer systems with an accurate free energy functional and is one of the most powerful theoretical tools for studying polymer equilibrium phase behavior~\cite{fredrickson2006equilibrium}. It has been widely used to investigate self-assembly and phase behavior of flexible and rigid polymer systems, polymer blends, thin films, and amphiphilic systems under both bulk and confined conditions~\cite{fredrickson2006equilibrium,he2024theory,matsen2012effect,he2024phase,xie2014macromolecular,shen2025defect}.
Mathematically, the SCFT model is a high-dimensional, nonlocal, multi-solution, and multi-parameter nonlinear variational problem, making even a single calculation computationally demanding. 
Constructing a phase diagram further requires calculating the free energies of all candidate phases at numerous parameter points, making phase diagram construction time-consuming and computationally expensive.

In recent years, data-driven strategies
have been developed to accelerate the construction of polymeric phase diagrams~\cite{nakamura2020phase,aoyagi2021deep,xuan2023machine,dong2023inverse,dong2025ai,zhao2021autonomous,dai2020efficient}. 
Recent studies have combined deep neural networks~\cite{nakamura2020phase,aoyagi2021deep} and convolutional neural networks~\cite{dong2023inverse, dong2025ai} with sample data to predict polymeric phase diagrams.
Meanwhile, adaptive sampling strategies, such as learning phase labels~\cite{zhao2021autonomous,dai2020efficient} and Bayesian optimization~\cite{zhao2021autonomous,dai2020efficient,dong2023inverse,dong2025ai}, have further improved the efficiency of phase boundary prediction. Accurate phase diagrams are crucial for determining the stability ranges of different ordered phases, elucidating phase transition behavior, and providing reliable guidance for materials design. Methods based on phase label prediction typically identify the stable phase without providing the free energies of candidate phases. Free energy surrogate models enable phase diagram construction by comparing the free energies of candidate phases and allow quantitative analysis of phase competition near phase boundaries. A previous machine learning study~\cite{xuan2023machine} constructed a Hamiltonian surrogate model for flexible AB diblock copolymers using a dataset of $24167$ SCFT-generated samples. However, generating such a large dataset is computationally demanding and time-consuming.
Therefore, constructing free energy surrogate models using fewer SCFT samples (training data generated by performing SCFT calculations at sampling locations) while enabling quantitative evaluation and control of prediction errors remains a challenge in efficient phase diagram prediction.

To address this challenge, we propose a data-driven adaptive multi-fidelity Kriging (AMFK) framework for rapid phase diagram prediction.
The AMFK framework constructs a free energy surrogate model for each candidate phase and identifies the stable phase by comparing their free energies.
The core idea is to first use global generalized polynomial chaos (gPC) surrogate models to capture the overall trends of free energy, and then integrate SCFT samples with gPC predictions within identified sensitive parameter subregions to update local MFK surrogate models, thereby improving phase diagram prediction accuracy. The phase diagrams obtained using AMFK for the AB diblock copolymer system and AMFK followed by local boundary correction for T-shaped liquid crystalline molecules (TLCMs) agree with uniform grid SCFT results. The corresponding total numbers of SCFT calculations are below $19\%$ of those required by the uniform grid method. Comparative studies further evaluate the contributions of parameter subregion identification, adaptive sampling, and local surrogate model updates to improving the accuracy of phase diagram prediction. This method effectively balances the trade-off between computational cost and prediction accuracy, providing an efficient approach for constructing polymeric phase diagrams.

\section{Method}
\label{sec:theory_framework}

This section presents the proposed adaptive framework for phase diagram prediction. We first introduce the SCFT-based stable phase identification, followed by global gPC surrogate modeling and local MFK correction. These components are then integrated into the AMFK framework, which adaptively concentrates high-fidelity sampling on subregions where competing phases have similar free energies. High-fidelity samples are obtained from computationally expensive full-order models, such as SCFT. In contrast, low-fidelity samples are generated by approximate models at a lower computational cost but with reduced accuracy.

\subsection{Phase Diagram Construction Using Self-Consistent Field Theory}

SCFT is an important theoretical framework for investigating the equilibrium structures and phase behavior of inhomogeneous polymeric systems. The SCFT free energy functional $F$ depends on the monomer species, molecular chain topology, and conformational statistics of the system under study~\cite{fredrickson2006equilibrium}. The SCFT models for polymer systems investigated in this work are presented in Supporting Information (SI). Here, we present the general procedure for constructing phase diagrams.

Let
\(
\bm{\xi}=(\xi_1,\ldots,\xi_m)\in\Omega\subset\mathbb{R}^{m}
\)
denote a point in the $m$-dimensional parameter domain $\Omega$, where $\xi_r$ is the $r$-th input parameter, $r=1,\,2,\,\ldots,\,m$. Let $\mathcal{G}=\{p_{1},\,p_{2},\,\ldots,\,p_{N_{\mathrm{p}}}\}$ denote the set of candidate phases, where $N_{\mathrm{p}}$ is the number of candidate phases. At each parameter location $\bm{\xi}$, the free energy of each candidate phase $F_{p}(\bm{\xi})$, $p\in \mathcal{G}$ is calculated using SCFT. The candidate phase with the lowest free energy is identified as the thermodynamically stable phase, and the phase label at $\bm{\xi}$ is defined as,
\begin{equation}
\text{flag}(\bm{\xi})
=
\underset{p\in\mathcal{G}}{\operatorname{argmin}}
\, F_{p}(\bm{\xi}),
\qquad
\bm{\xi}\in\Omega.
\label{eq:SCFT_phase_indicator}
\end{equation}
The phase diagram is then constructed from the phase labels $\text{flag}(\bm{\xi})$ at each point $\bm{\xi}$ in the parameter domain $\Omega$. However, phase diagram construction requires the calculation of the free energies of all candidate phases at numerous parameter points, making it computationally expensive. Therefore, constructing free energy surrogate models for all candidate phases using limited SCFT data to accurately predict phase diagrams remains a key challenge.    

\subsection{Global gPC Surrogate Model for Free Energy}
\label{subsec:gpc_global_surrogat}

To reduce the computational cost of phase diagram construction,
a low-cost surrogate model can be constructed using approaches
such as gPC, shallow neural networks~\cite{rspa2020}, or simplified physical
models~\cite{fernandez2016review}. In this work, gPC is selected for its ability to
efficiently approximate smooth parameter dependence through
a polynomial expansion that is inexpensive to evaluate.
It is used to construct a low-fidelity free energy surrogate
model for each candidate phase from a small set of
high-fidelity free energy samples.
This surrogate captures the overall parameter dependence
of the free energy and serves as the low-cost baseline
for subsequent local MFK correction.

The gPC surrogate approximation $\widehat F^{\mathrm{gPC}}(\bm{\xi})$ to the high-fidelity free energy $F(\bm{\xi})\in\mathbb{R}$ at parameter location $\bm{\xi}$ is expressed as the truncated expansion,
\begin{equation}
F(\bm{\xi})\approx\widehat F^{\mathrm{gPC}}(\bm{\xi})=
\sum_{\boldsymbol{\alpha}\in\mathcal{A}_{m,\hat p}}
c_{\boldsymbol{\alpha}}
\Psi_{\boldsymbol{\alpha}}(\boldsymbol{\xi})
=
\sum_{\boldsymbol{\alpha}\in\mathcal{A}_{m,\hat p}}
c_{\boldsymbol{\alpha}}
\prod_{r=1}^{m}\psi_{\alpha_r}^{(r)}(\xi_r),
\qquad \boldsymbol{\xi}\in\Omega,
\label{eq:gpc_surrogate}
\end{equation}
where $m$ is the dimension of the parameter space, and $\hat p$ is the
user-specified maximum total polynomial degree.
The total-degree index set
$\mathcal{A}_{m,\hat p}
=\{\bm{\alpha}\in\mathbb{N}_0^m:
\|\bm{\alpha}\|_1\leq\hat p\}$
specifies the basis functions retained in the expansion,
where $\|\bm{\alpha}\|_1=\sum_{r=1}^{m}\alpha_r$.
The vector
$\bm{\alpha}=(\alpha_1,\ldots,\alpha_m)\in\mathbb{N}_0^m$
is an index vector, with $\mathbb{N}_0^m$ denoting the set
of $m$-dimensional vectors with nonnegative integer components.
Each component $\alpha_r\in\mathbb{N}_0$ denotes the polynomial
order associated with the $r$-th input parameter $\xi_r$,
for $r=1,\ldots,m$.
The quantity $c_{\bm{\alpha}}$ denotes the corresponding
expansion coefficient, whereas $\Psi_{\bm{\alpha}}$ represents
the multivariate orthogonal basis function constructed as the
tensor product of the univariate polynomials
$\psi_{\alpha_r}^{(r)}$ of degree $\alpha_r$.

To determine the gPC expansion
coefficients $c_{\bm{\alpha}}$ through least-squares fitting~\cite{hampton2015coherence}, we introduce $N_{\mathrm{tr}}$ high-fidelity training samples
$\{(\bm{\xi}^{(i)},F(\bm{\xi}^{(i)}))\}_{i=1}^{N_{\mathrm{tr}}}$\lc{.}
The coefficient vector $\bm c=[c_{\bm{\alpha}_1},\ldots,c_{\bm{\alpha}_P}]^{\mathrm T}$ satisfies,
\begin{equation*}
\bm c
=
\underset{\bm v\in\mathbb{R}^{P}}{\operatorname{argmin}}
\frac{1}{N_{\mathrm{tr}}}
\sum_{i=1}^{N_{\mathrm{tr}}}
\left[
F(\bm{\xi}^{(i)})
-
\sum_{j=1}^{P}
v_j\Psi_{\bm{\alpha}_j}(\bm{\xi}^{(i)})
\right]^2\lc{,}
\end{equation*}
where $\bm v\in\mathbb R^P$ denotes the optimization variable, and $P$ denotes the number of retained basis functions, or equivalently, the cardinality of the index set $\mathcal{A}_{m,\hat p}$, with $P=|\mathcal{A}_{m,\hat p}|=\binom{m+\hat p}{\hat p}$. Once the coefficient vector $\bm c$ is determined, the gPC surrogate model in Equation~\eqref{eq:gpc_surrogate} can efficiently predict free energy within the parameter domain.

The gPC surrogate models provide low-cost free energy predictions for each candidate phase throughout the parameter domain. However, their accuracy may be insufficient to identify the stable phase near phase boundaries, where the free energy differences between competing phases are small. To improve the free energy prediction accuracy in these regions, the next section introduces MFK for local correction of the gPC surrogate models.

\subsection{MFK Surrogate Models for Free Energy}
\label{subsec:mfk_local_correction}
To improve the accuracy of phase diagram prediction, we employ MFK to locally correct the free energy surrogate model for each candidate phase. The construction of the MFK free energy surrogate model is described below.
Following the autoregressive MFK
formulation~\cite{kennedy2000predicting,forrester2007multi},
the high-fidelity free energy is modeled as,
\begin{equation}
F(\bm{\xi})
=
\rho\widehat F^{\mathrm{LC}}(\bm{\xi})
+
\delta(\bm{\xi}),
\label{eq:mfk_autoregressive_main}
\end{equation}
where $\widehat F^{\mathrm{LC}}$ is the free energy predicted by the low-cost surrogate model and serves as the baseline for local correction, and $\rho$ is a scale factor.
The discrepancy $\delta$ is modeled as a Gaussian
process~\cite{kennedy2000predicting,perdikaris2015multi},
$\delta(\bm{\xi})\sim\mathcal{GP}
\bigl(m_{\delta},K_{\delta}(\bm{\xi},\bm{\xi}')\bigr)$,
with constant mean $m_{\delta}$ and covariance kernel
$K_{\delta}$, where $\bm{\xi}'$ denotes another
parameter location. 

Let $\Xi_{\mathrm h}
=\{\bm{\xi}_{\mathrm h}^{(j)}\}_{j=1}^{n_{\mathrm h}}$
denote the set of $n_{\mathrm h}$ high-fidelity sampling
locations. The discrepancy observations at these locations
form the column vector $\bm d\in\mathbb{R}^{n_{\mathrm h}}$,
whose entries are
$d_j=\delta(\bm{\xi}_{\mathrm h}^{(j)})
=F(\bm{\xi}_{\mathrm h}^{(j)})
-\rho\widehat F^{\mathrm{LC}}(\bm{\xi}_{\mathrm h}^{(j)})$,
$j=1,\ldots,n_{\mathrm h}$.
Conditioning the discrepancy process on the observed vector
$\bm d$ and adding its posterior mean to the scaled low-cost
prediction $\rho\widehat F^{\mathrm{LC}}(\bm{\xi})$
gives the MFK posterior mean~\cite{kennedy2000predicting},
\begin{equation}
\widehat F^{\mathrm{MFK}}(\bm{\xi})
=
\rho\widehat F^{\mathrm{LC}}(\bm{\xi})
+
m_{\delta}
+
\bm k_{\delta}^{\mathrm T}(\bm{\xi})
\bm K_{\delta}^{-1}
\left(
\bm d-m_{\delta}\bm 1_{n_{\mathrm h}}
\right),
\label{eq:mfk_mean_main}
\end{equation}
where $\bm 1_{n_{\mathrm h}}$ is the
$n_{\mathrm h}$-dimensional vector of ones. The posterior mean provides corrected free energy predictions
at the parameter location $\bm{\xi}$.
For the given baseline and fitted model parameters,
the predictive variance is,
\begin{equation}
\mathcal S(\bm{\xi})
=
K_{\delta}(\bm{\xi},\bm{\xi})
-
\bm k_{\delta}^{\mathrm T}(\bm{\xi})
\bm K_{\delta}^{-1}
\bm k_{\delta}(\bm{\xi}).
\label{eq:mfk_variance_main}
\end{equation}
The covariance matrix and covariance vector are defined as
$\bm K_{\delta}=K_{\delta}(\Xi_{\mathrm h},\Xi_{\mathrm h})$
and
$\bm k_{\delta}(\bm{\xi})
=K_{\delta}(\Xi_{\mathrm h},\bm{\xi})$,
respectively.  The predictive variance $\mathcal S(\bm{\xi})$ quantifies
uncertainty in the discrepancy model and thereby guides
adaptive sampling.

\subsection{AMFK: Phase Diagram Prediction Using Data-Driven Adaptive MFK}
\label{subsec:adaptive_sampling}

\begin{figure}[!htbp]
  \centering
  \includegraphics[width=0.86\linewidth]{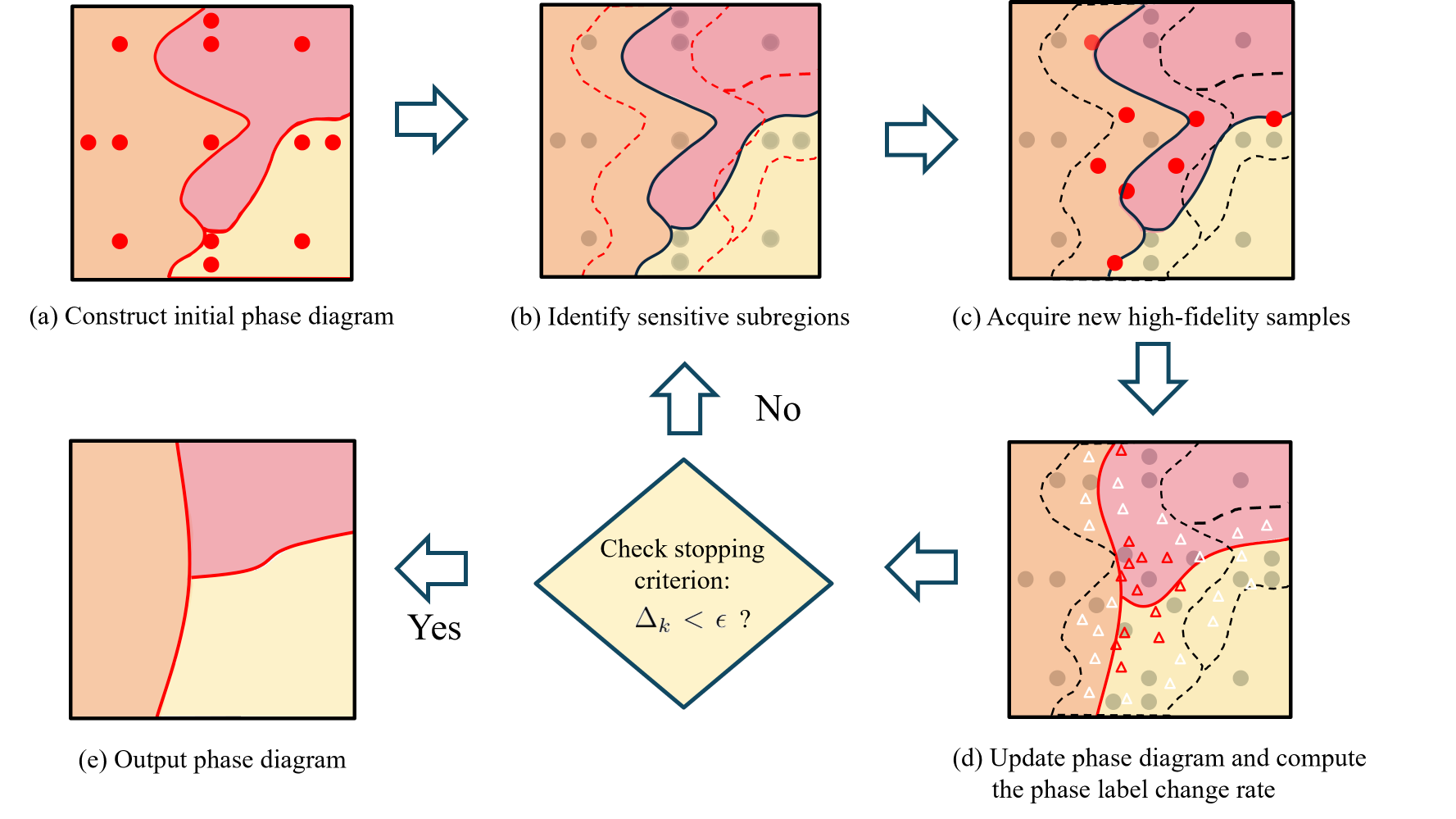}
  \caption{ Schematic illustration of phase diagram prediction using the AMFK framework. 
  Grey and red dots represent existing and newly selected high-fidelity samples at the current step, respectively. Dashed lines outline adaptively identified sensitive parameter subregions, and solid lines represent predicted phase boundaries. The phase label change rate $\Delta_k$ is calculated using Equation \eqref{eq:stopping_delta_main} as the ratio of the number of red triangles to the total number of red and white triangles in (d).
  }
  \label{fig_workflow}
\end{figure}

The gPC surrogate models capture the overall trends of the free energy throughout the parameter domain, but their local predictive accuracy may be insufficient. MFK can improve the predictive accuracy of the surrogate model by incorporating additional high-fidelity samples. However, these additional samples increase the computational cost, and the resulting free energy surfaces may still lack sufficient smoothness. The free energy differences between competing phases are small near phase boundaries, thus accurate boundary identification requires higher accuracy in free energy predictions. Motivated by this observation, we propose the AMFK framework that adaptively identifies sensitive parameter subregions, strategically selects additional samples within these subregions, and applies local MFK corrections to the corresponding free energy surrogate models. The overall workflow is illustrated in Figure~\ref{fig_workflow}
and consists of the following five steps.

\begin{description}[leftmargin=1.8cm,labelwidth=2cm,labelsep=0.15cm,style=multiline,itemsep=0.1em]

\item[\textbf{Step (1):}]
A low-cost gPC surrogate model is constructed for the free energy of each candidate phase. The predicted free energies are then compared to generate the initial low-fidelity phase diagram (Figure~\ref{fig_workflow}\,(a)).

\item[\textbf{Step (2):}]

Sensitive parameter subregions are initially identified from
the predicted phase boundaries. In subsequent iterations,
these subregions are  updated using the locations
of phase label changes, the locations of deviations from local
boundary smoothness, or the union of these two sets (Figure~\ref{fig_workflow}\,(b)).

\item[\textbf{Step (3):}]
High-fidelity samples are selected within these sensitive parameter subregions using the weighted sampling strategy (Figure~\ref{fig_workflow}\,(c)).

\item[\textbf{Step (4):}]
The additional high-fidelity samples are incorporated into the MFK framework to locally update the free energy surrogate models, resulting in the corrected phase boundaries shown as red lines in Figure~\ref{fig_workflow}\,(d).

\item[\textbf{Step (5):}]
The phase label change rate is used to determine whether further updates are required. If the rate is greater than or equal to the prescribed stopping threshold $\epsilon$, the procedure returns to Step~(2). Otherwise, the iteration
terminates and the current phase diagram is returned as the output phase diagram
(Figure~\ref{fig_workflow}\,(e)).

\end{description}

The following subsections provide a detailed description of the procedures for identifying sensitive parameter subregions, adaptively selecting high-fidelity samples, locally updating the surrogate model, and applying the stopping criterion.

\subsubsection{Adaptive Identification of Sensitive Parameter Subregions}
\label{subsubsec:sensitive_regions}

Sensitive parameter subregions are local regions where stable phase
identification is sensitive to free energy prediction errors, thus
requiring higher surrogate model accuracy. To concentrate additional high-fidelity samples and local surrogate model updates in these regions, we use identification criteria appropriate to each iteration stage. Initially, sensitive parameter subregions are identified based on the predicted phase boundaries. In subsequent iterations, these subregions are identified from changes in phase labels between successive iterations. For systems expected to exhibit smooth phase boundaries, local irregularities in the predicted boundaries provide an additional criterion for subregion identification.

When the sensitive parameter subregions are first identified
($k=1$), the initial predicted phase boundaries are used
because no information from previous iterations is available.
Specifically, the parameter domain $\Omega$ is first
discretized into a fixed background point set
$\Xi_{\mathrm{Bkg}}$. The phase label $\text{flag}(\bm{\xi}^{(i)})$ of each background
point $\bm{\xi}^{(i)}$ is determined according to
Equation~\eqref{eq:SCFT_phase_indicator}, using the free
energies predicted by the current surrogate models.
Background points whose phase labels differ from those
of adjacent background points are identified as boundary
points. These points constitute the initial boundary
point set $\Xi_{\mathrm{bdry}}^{0}$.

For subsequent iterations ($k\geq2$), sensitive parameter
subregions are identified using the phase label change point set
$\Xi_{\mathrm{mark}}^{k-1}$, the boundary irregularity point set
$\Xi_{\mathrm{irr}}^{k-1}$, or their union.
To construct $\Xi_{\mathrm{mark}}^{k-1}$, the phase labels
$\mathrm{flag}_{k-1}$ and $\mathrm{flag}_{k-2}$ from two
successive iterations are compared at each background point.
Points whose phase labels have changed are included in
$\Xi_{\mathrm{mark}}^{k-1}$.
Here, $\mathrm{flag}_{0}$ denotes the phase labels predicted
by the global gPC surrogate models.
For systems known to have smooth phase boundaries, local
irregularities in the phase label distribution near the
boundaries can also be used as an identification criterion.
The points identified by this criterion constitute the
irregularity point set $\Xi_{\mathrm{irr}}^{k-1}$.
Such irregularities include pronounced local oscillations
of the predicted boundaries, isolated points whose labels
differ from those of their neighbors, and regions where
phase labels alternate frequently.

To extend these discrete point sets into parameter regions
used for local modeling and sampling, define the point set
guiding region selection at iteration $k$ as,
\begin{equation*}
\begin{cases}
A^{1}=\Xi_{\mathrm{bdry}}^{0}, & k=1,\\[1mm]
A^{k}\in
\left\{
\Xi_{\mathrm{mark}}^{k-1},\;
\Xi_{\mathrm{irr}}^{k-1},\;
\Xi_{\mathrm{mark}}^{k-1}\cup\Xi_{\mathrm{irr}}^{k-1}
\right\},
& k\geq2.
\end{cases}
\end{equation*}
{The sensitive parameter subregions are constructed from the
spatial distribution of $A^k$. Specifically, the point set
$A^k$ is partitioned into $L_k$ groups
$\{A_\ell^k\}_{\ell=1}^{L_k}$ based on the phase labels at each point and the spatial connectivity of the corresponding points.
Points sharing the same pair of phase labels and
belonging to the same connected region are grouped
together, while spatially separated features are
treated separately. 
}

For each group, a local parameter subregion is defined as
$Q_\ell^k=\{\bm{\xi}\in\Omega:
\operatorname{dist}(\bm{\xi},A_\ell^k)\leq r_k\}$,
where $\operatorname{dist}(\bm{\xi},A_\ell^k)$ denotes
the minimum distance from $\bm{\xi}$ to $A_\ell^k$.
Since the groups are finite, nonempty, and pairwise disjoint,
the neighborhood radius $r_k>0$ can be chosen such that
$2r_k<\min_{\ell\neq j}\operatorname{dist}(A_\ell^k,A_j^k)$,
ensuring that the subregions are pairwise disjoint.
Here, $\operatorname{dist}(A_\ell^k,A_j^k)
=\min_{\bm a\in A_\ell^k,\,\bm b\in A_j^k}\|\bm a-\bm b\|$.
The separation constraint is omitted when $L_k=1$.
The resulting sensitive parameter region is defined as
\begin{equation*}
\Omega_{\mathrm{sens}}^k
=
\bigcup_{\ell=1}^{L_k}Q_\ell^k.
\end{equation*}

\subsubsection{\newlc{Adaptive High-Fidelity Sampling}}
\label{subsubsec:adaptive_sampling_details}

At the \(k\)-th iteration, once the sensitive parameter subregions \(\Omega_{\mathrm{sens}}^k\) have been identified, we define the candidate phase sampling set \(\mathcal C_{p,k}(\Omega_{\mathrm{sens}}^k)\) for each candidate phase ($p\in\mathcal G$) by selecting background points within these subregions that are not yet included in the training dataset for that candidate phase. The sampling priority of each candidate point is assessed using three complementary indicators: the predictive variance \(\mathcal S_{p,k}(\bm\xi)\) of the current local MFK model,  the inverse absolute free energy difference \(\mathcal B_k(\bm\xi)\) between the two candidate phases with the lowest free energies at \(\bm\xi\), and the Euclidean distance \(\mathcal D_{p,k}(\bm\xi)\) from \(\bm\xi\) to the nearest existing high-fidelity sample point for phase \(p\). For the first adaptive sampling step ($k=1$), the local MFK model is not yet available. Therefore, the predictive variance term $\mathcal{S}_{p,1}(\bm{\xi})$ can be set to a constant independent of $\bm{\xi}$. From
the second adaptive iteration ($k\geq2$), the predictive
variance of the local MFK model is included in the sampling
priority calculation. Each indicator is normalized independently to the interval $[0,1]$, yielding \(\widehat{\mathcal S}_{p,k}(\bm\xi)\), \(\widehat{\mathcal B}_k(\bm\xi)\), and \(\widehat{\mathcal D}_{p,k}(\bm\xi)\), respectively. If two candidate phases have the same lowest predicted free energy at $\boldsymbol{\xi}$, the normalized indicator $\widehat{\mathcal B}_k(\boldsymbol{\xi})$ is set to its maximum value of $1$, giving this point the highest sampling priority under this indicator.

The next high-fidelity sampling location is then determined by,
\begin{equation}
\bm{\xi}_{p,\mathrm{next}}^{k}
=
\underset{\bm{\xi}\in\mathcal C_{p,k}(\Omega_{\mathrm{sens}}^{k})}{\operatorname{argmax}}
\left[
{w_1}\widehat{\mathcal{S}}_{p,k}(\bm{\xi})
+
{w_2}\widehat{\mathcal{B}}_{k}(\bm{\xi})
+
{w_3}\widehat{\mathcal{D}}_{p,k}(\bm{\xi})
\right],
\label{eq:adaptive_acquisition_main}
\end{equation}
where $w_i\geq0$ and $w_1+w_2+w_3=1$. At each adaptive iteration, candidate points are ranked by the scores computed using Equation~\eqref{eq:adaptive_acquisition_main}. Additional points are selected for high-fidelity evaluation in descending order of these scores, with the ranking held fixed throughout the iteration. The newly computed samples are then appended to the phase-specific training set to obtain the updated dataset \(\Xi_{p,\mathrm{train}}^k\).

\subsubsection{\newlc{Local Updating of Surrogate Models}}
\label{subsubsec:local_surrogate_update}
Since some candidate phases do not appear in a sensitive parameter subregion or exhibit large free energy differences from competing phases, their influence on the phase diagram evolution in that subregion is limited. Therefore, local surrogate model updates are not required for all candidate phases. At the $k$-th iteration, for each sensitive parameter subregion $\mathcal Q\subset\Omega_{\mathrm{sens}}^k$, let $\mathcal G_{\mathrm{loc}}^{k}(\mathcal Q)$ denote the set of candidate phases requiring local surrogate model updates within $\mathcal Q$. This set initially contains all stable phases in $\mathcal Q$. As the local surrogate models are updated, any additional candidate phases predicted to be stable within this subregion are added to the set. 
For each candidate phase requiring a local update, the surrogate model is trained using all sample data for that phase within $\mathcal Q$. The locally updated multi-fidelity free energy surrogate for phase $p$ at iteration $k$ is defined as,
\begin{equation*}
\widehat F_{p,k}(\bm{\xi})
=
\begin{cases}
\widehat F_{p,k}^{\mathrm{MFK}}(\bm{\xi}),
& \bm{\xi}\in\mathcal Q
\text{ and }p\in\mathcal{G}_{\mathrm{loc}}^{k}(\mathcal Q),\\
\widehat F_{p,k-1}(\bm{\xi}),
& \text{otherwise}.
\end{cases}
\label{eq:amfk_composite_surrogate}
\end{equation*}
Subsequently, using the updated free energy $\widehat F_{p,k}(\bm{\xi})$, the phase labels are redetermined according to Equation~\eqref{eq:SCFT_phase_indicator}, and the phase diagram is updated accordingly. 

\subsubsection{Termination Criteria and Prediction Accuracy Evaluation of AMFK}
To quantify the stability of the predicted phase diagram between two successive adaptive iterations, the phase label change rate is defined as,
\begin{equation}
\Delta_k
=
\frac{|\Xi_{\mathrm{mark}}^{k}|}
{|\Xi_{\mathrm{Bkg}}|},
\label{eq:stopping_delta_main}
\end{equation}
where $|\cdot|$ denotes the cardinality of a set. In Figure~\ref{fig_workflow}\,(d), $\Delta_k$ corresponds to the ratio of red triangles to the total number of red and white triangles. If $\Delta_k \geq \epsilon$, the adaptive procedure continues. Otherwise, the iteration terminates, and the current phase diagram is taken as the final prediction.

The AMFK stopping criterion measures the stability of the predicted phase diagram between successive iterations. However, it does not directly quantify the predictive accuracy of either the phase diagram or the free energy surrogate models for each candidate phase. To assess the accuracy of the surrogate models and the effect of adaptive updates, the free energy error is calculated using validation samples excluded from the training set. For candidate phase \(p\), \(F_p(\bm{\xi})\) denotes the high-fidelity reference free energy, whereas \(\widehat F_{p,k}(\bm{\xi})\) represents the free energy predicted by the surrogate model at the \(k\)-th iteration. The free energy error for candidate phase $p$ at iteration $k$ is defined as,
\begin{equation}
\mathcal{E}^{\mathrm{FE}}_{p,k}
=
\left[
\frac{1}{N_{\mathrm{val}}}
\sum_{i=1}^{N_{\mathrm{val}}}
\left(
F_p\left(\bm{\xi}_{\mathrm{val}}^{(i)}\right)
-
\widehat{F}_{p,k}\left(\bm{\xi}_{\mathrm{val}}^{(i)}\right)
\right)^2
\right]^{1/2}.
\label{eq:free_energy_error}
\end{equation}
Here, $N_{\mathrm{val}}$ denotes the number of validation samples, whereas $\bm{\xi}_{\mathrm{val}}^{(i)}$ represents the $i$-th validation sample location. 

\subsection{General Simulation Settings}
\label{sec_GSS}
This section presents the parameter settings used for constructing the phase diagrams of flexible AB diblock copolymers and TLCMs with the AMFK method. The SCFT models and corresponding numerical solution algorithms for these two systems are described in SI sections \ref{SCFT:AB} and \ref{SCFT:TLCMs}, respectively. The free energies obtained from SCFT calculations are used as high-fidelity training data for the surrogate models. In the MFK construction, the low-fidelity free energy data are generated using a two-dimensional second-order Legendre gPC surrogate model. Under the second-order total-degree truncation, the gPC expansion contains six basis functions. Therefore, to uniquely determine the expansion coefficients, the design matrix must have full column rank, which requires
at least $P=6$ training samples in this case~\cite{xiu2010numerical,Marzouk2009ASC}. To construct the gPC surrogate model, $13$ initial parameter points are selected using a level-2 Smolyak sparse grid  (SI Section~\ref{SI:Smolyak}). All SCFT sampling points at these parameter locations form the initial training set, regardless of convergence, while only converged free energy data for each candidate phase are used to construct its free energy surrogate model. For both systems, the parameter domain is discretized into a uniform grid, and the grid points within the ordered phase region form the background point set $\Xi_{\mathrm{Bkg}}$. The background grid spacings are $\Delta\chi=0.01$ and $\Delta f=0.01$ for the flexible AB diblock copolymer system, and $\Delta\chi=0.01$ and $\Delta f_B=0.01$ for the TLCM system. 

To facilitate sensitive parameter subregion selection and local surrogate model updates, we use rectangular subregions in the numerical implementation. Specifically, following the criteria described in Section~\ref{subsubsec:sensitive_regions}, we manually select non-overlapping rectangular subregions $Q_\ell^k$ that cover the corresponding point groups and their surrounding parameter regions. This selection is not unique. The sensitive parameter subregions identified using these criteria for the flexible AB diblock copolymer and TLCM systems are shown in Figures~\ref{ABlocalarea} and~\ref{T_localarea}, respectively. For each phase and subregion, $4$ points are initially selected in the first AMFK iteration and $3$ points in subsequent AMFK iterations. The new samples are used to construct a trial update of the local surrogate model. If the phase indicators within the subregion remain unchanged after the trial update, sampling for that phase in the subregion stops for the current iteration, and the previous local surrogate model is retained.
Otherwise, the surrogate model is updated using the converged SCFT samples. If this update changes the predicted phase labels $\mathrm{flag}(\bm{\xi})$ within the subregion, additional sampling points are selected according to the original score ranking, and surrogate model updates continue until newly added converged SCFT samples no longer change these phase labels. In this work, $\rho$ is fixed at $1$, and a Gaussian kernel is used for the discrepancy covariance function $K_\delta(\bm\xi,\bm\xi')$.
The mean parameter $m_\delta$ and the kernel hyperparameters are jointly estimated by maximum likelihood~\cite{forrester2007multi}. The relative acquisition weights $(w_1,w_2,w_3)$ are set to $(1/4,1/2,1/4)$ for the AB diblock copolymer and to $(1/4,1/4,1/2)$ for the TLCM system. The stopping tolerance for the phase label change rate is set to $\epsilon=5\%$, unless otherwise stated. The predictive variance term for the first adaptive sampling step is set to $\mathcal{S}_{p,1}(\bm{\xi})=0$ and excluded from normalization.

\section{Numerical Results and Discussion}
All numerical computations in this work are performed on a high-performance computing server equipped with two Intel Xeon Silver 4309Y processors and 64 GB of RAM. The SCFT calculations for the TLCM system are performed using a C language implementation and run in parallel on 12 CPU cores. The SCFT calculations for the flexible AB diblock copolymer system and the AMFK framework are both implemented in MATLAB and executed on a single CPU core. All reported computational times are measured under the corresponding configurations described above. The offline time reported in Tables \ref{tab:ABnum} and \ref{tab:offline_online_err} includes SCFT calculations, surrogate model training, and hyperparameter estimation.

\subsection{Efficiency of AMFK for Phase Diagram Prediction}

This section details the specific implementation process of applying the AMFK method to the phase diagram prediction for flexible AB diblock copolymers and TLCMs.
We use uniform grid SCFT calculations as a reference to evaluate the computational efficiency of AMFK.

\subsubsection{ Flexible AB Diblock Copolymers}
For the flexible AB diblock copolymer system, lamellar (L), cylindrical (C), body-centered-cubic spherical (BCC), and double gyroid (DG) structures are considered as candidate phases (Figure \ref{fig_landidateAB}). 
Considering the symmetry, we only sample the left portion of the phase diagram, and draw it in the ranges of $0.1\le f \le 0.5$ and $0.1\le \chi \le 0.4$. When constructing the phase diagram using SCFT, we set the degree of polymerization to $N=100$ and discretize the parameter domain into a uniform $21\times16$ grid. 

\begin{figure}[!htb]
  \centering  \includegraphics[width=0.85\linewidth]{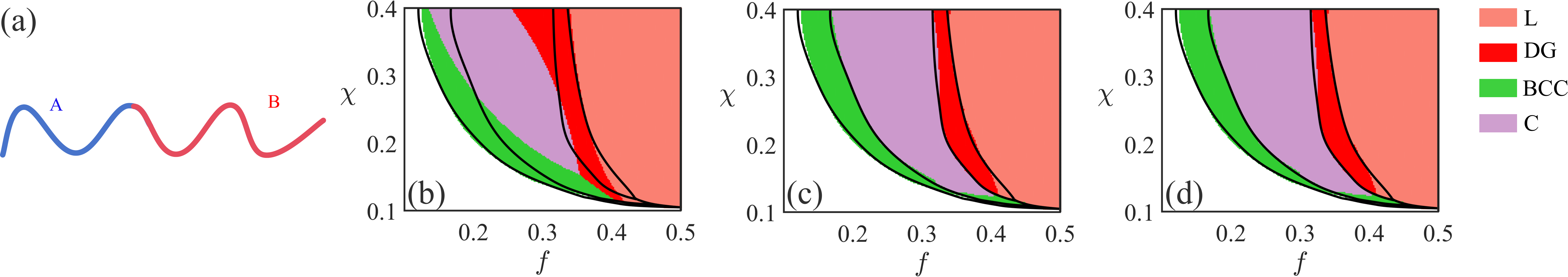}
  \caption{(a) Molecular architecture of a flexible AB diblock copolymer. (b) Low-fidelity phase diagram generated by the gPC method (${k}=0$). (c) Phase diagram updated after one AMFK iteration (${k}=1$). (d) Final AMFK-predicted phase diagram obtained (${k}=2$). The solid black lines represent the phase boundaries computed by SCFT.}
  \label{fig_phase_diagram_AB}
\end{figure}

When constructing the phase diagram using the AMFK framework, we first carry out SCFT calculations for the four candidate phases at $13$ initial parameter locations, 
yielding $52$ SCFT samples that form the initial training set. This training set contains at least $6$ converged SCFT solutions for each candidate phase, satisfying the minimum sample requirement for gPC modeling. Therefore, these converged SCFT solutions are used to construct gPC free energy surrogate models for each candidate phase. \hzj{ To restrict AMFK sampling to the ordered region and reduce unnecessary SCFT calculations in the disordered region, we first locate the order-disorder boundary. Starting from the initial SCFT samples, we select additional parameter locations for SCFT calculations using the bisection method described in the SI Section~\ref{SI:phaseboundary}. At each parameter location, we first use the gPC surrogate models to predict the free energies of all candidate ordered phases, then select the structure with the lowest predicted free energy for SCFT calculation. A total of $23$ SCFT calculations are performed to locate the order-disorder phase boundary. Including the initial samples, a total of $75$ SCFT samples are used to construct the initial low-fidelity phase diagram shown in Figure~\ref{fig_phase_diagram_AB}\,(b).
}

Subsequently, the initial low-fidelity phase diagram is iteratively updated using the AMFK framework.
In the first iteration ($k=1$), we identify $5$ sensitive parameter subregions (Figure \ref{ABlocalarea}\,(a)) that collectively cover all phase boundaries. The selection of these subregions is not unique.
Within these subregions, we use the weighted sampling strategy to  select $109$ additional SCFT samples across all candidate phases (Figure \ref{fig_AB_sample} at $k=1$). In each subregion, these additional samples are used to update the local free energy surrogate models, yielding the updated phase diagram shown in Figure~\ref{fig_phase_diagram_AB}\,(c). Meanwhile, $\Delta=14.84\%$, which still exceeds $\epsilon=5\%$ and requires further updates to the surrogate models.
At $k=2$, we manually identify $2$ sensitive parameter subregions (Figure \ref{ABlocalarea}\,(b)) based on the local nonsmoothness of the predicted phase boundaries and add $15$ additional training samples across all candidate phases (Figure \ref{fig_AB_sample} at $k=2$). After this update, $\Delta$ decreases to $0.43\%$, below $\epsilon$, yielding the final phase diagram (Figure~\ref{fig_phase_diagram_AB}\,(d)). 
Interestingly, the AMFK-predicted phase diagram (interfaces between the colored regions) 
is in agreement with that obtained from uniform grid SCFT calculations (black solid lines).
The AMFK method achieves this agreement with only $199$ SCFT calculations, compared with $1344$ for the uniform grid method. Surrogate model predictions require substantially less time than SCFT calculations (Table~\ref{tab:ABnum}), and the AMFK method reduces the number of SCFT calculations by approximately $85.19\%$ compared with the uniform grid SCFT method.

\begin{table*}[htpb!]
\centering
\caption{
Comparison of the sample counts and wall-clock times required by AMFK and uniform grid SCFT to construct the phase diagram of flexible AB diblock copolymers. The AMFK computation time is divided into offline and online stages.
}
\label{tab:ABnum}
\begin{tabular}{lccccc}
\toprule
Phase 
& $\rm NUM_{\text{AMFK}}$  
& $\rm NUM_{\text{SCFT}}$ 
&  AMFK offline  (s) 
& AMFK online  (s) 
& SCFT (s) \\
\midrule
L  
& 39 
& 336
& $9.24\times10^{4}$
& $1.14\times10^{0~~}$ 
& $9.14\times10^{5}$ \\

DG 
& 50 
& 336  
& $1.25\times10^{5}$
& $8.08\times10^{-1}$ 
& $8.39\times10^{5}$ \\

BCC  
& 44 
& 336 
& $1.09\times10^{5}$
& $6.67\times10^{-1}$ 
& $8.32\times10^{5}$ \\

C  
& 66
& 336 
&$1.98\times10^{5}$
& $6.32\times10^{-1}$ 
& $9.33\times10^{5}$ \\
\midrule
Total 
& 199 
& 1344 
& $5.24\times10^{5}$ 
& $3.24\times10^{0~~}$ 
& $3.52\times10^{6}$ \\
\bottomrule
\end{tabular}
\end{table*}

\subsubsection{T-shaped Liquid Crystalline Molecules}

For the TLCM system, Smectic (Sme), Triangle (Tri), Square (Squ), Diamond (Dia), Dual-Pentagon (D-Pen), Pentagon (Pen), Hexagon (Hex), $\rm Hexagon_{8}$ ($\rm Hex_{8}$), and $\rm Hexagon_{10}$ ($\rm Hex_{10}$) are considered as candidate phases, as shown in Figure~\ref{fig_landidateTshaped}. 
The phase diagram is constructed as a function of the Flory-Huggins interaction parameter $\chi$ and the side chain length $f_B$, with $0.24\le \chi\le 0.46$ and $0.1\le f_B\le 0.7$.
For SCFT-based phase diagram construction, the parameter domain is discretized into a uniform $12\times31$ grid. Details of the parameter settings have been reported previously~\cite{he2024theory}.

\begin{figure}[!htb]
  \centering
  \includegraphics[width=0.85\linewidth]{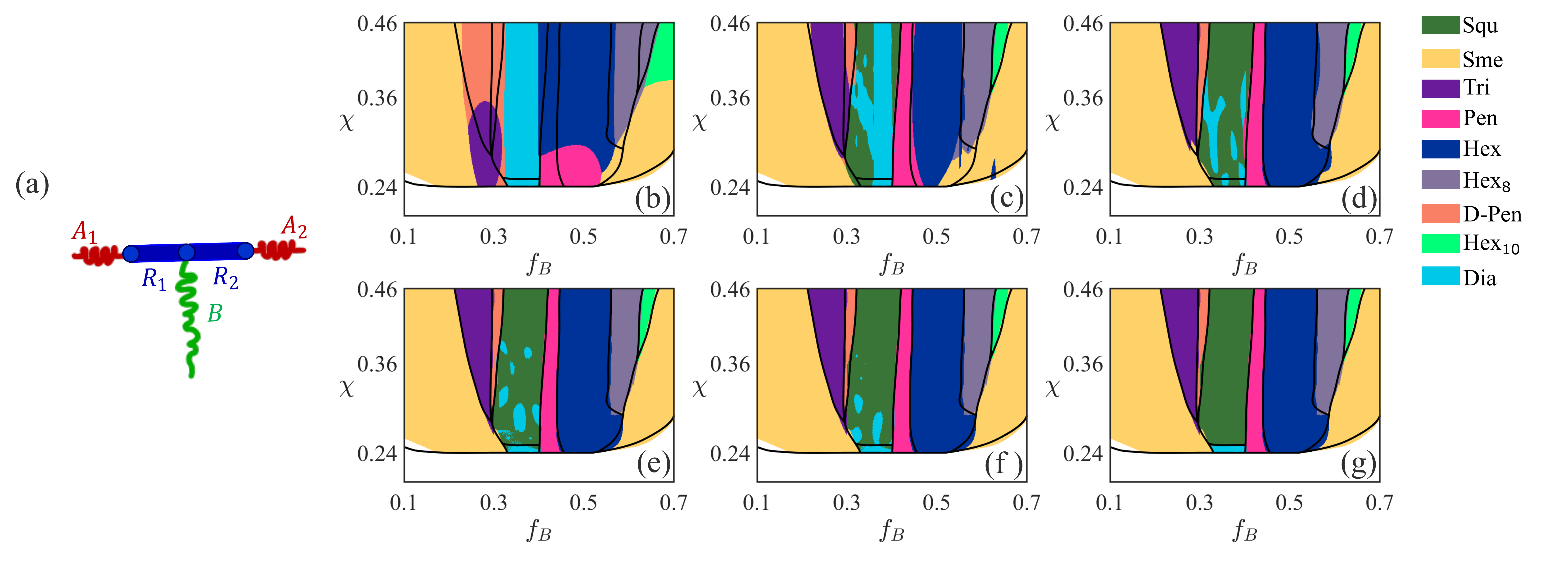}
  \caption{(a) Molecular architecture of a TLCM. (b) Low-fidelity phase diagram generated by gPC (${k}=0$).
  (c)--(f) represent the phase diagrams obtained after the first to fourth AMFK iterations, respectively.
  (c) ${k}=1$; (d) ${k}=2$; (e) ${k}=3$; (f) ${k}=4$. 
  (g) Phase diagram obtained by locally correcting the AMFK-predicted Dia-Squ phase boundary using $34$ additional SCFT calculations. The solid black lines represent the phase boundaries computed by SCFT.}

  \label{fig_phase_diagram_T}
\end{figure}

The AMFK phase diagram prediction begins with SCFT calculations for all nine candidate phases at $13$ initial parameter locations.
Only the Sme and Pen phases yield at least $6$ converged SCFT solutions, meeting the minimum sample requirement for gPC modeling. 
For the remaining candidate phases, additional parameter locations are randomly sampled near existing converged SCFT solutions and evaluated using SCFT until each candidate phase has at least $6$ converged SCFT solutions (Table \ref{table_T_sample}). Then, these samples are used to construct the gPC free energy surrogate model for each candidate phase. Similar to the AB diblock copolymer system, we first locate the ordered-nematic phase boundary through $24$ additional SCFT calculations to restrict AMFK sampling to the ordered region and reduce unnecessary SCFT calculations in the nematic region. A total of $156$ SCFT samples (Table~\ref{table_T_sample}, $k=0$) are used to construct the initial low-fidelity phase diagram shown in Figure~\ref{fig_phase_diagram_T}\,(b).

Subsequently, the initial low-fidelity phase diagram is iteratively updated using AMFK framework.
At $k=1$, we identify $3$ sensitive parameter subregions that cover all phase boundaries, with other valid subregion selections also possible. Within these subregions, the weighted sampling strategy selects $170$ additional SCFT samples to update the local surrogate models, yielding the phase diagram shown in Figure~\ref{fig_phase_diagram_T}\,(c). Because $\Delta=32\%$ after $k=1$ exceeds the stopping threshold $\epsilon=5\%$, the AMFK framework continues to update the phase diagram. A total of $254$ SCFT samples (Figures~\ref{fig_T_sample_1} and~\ref{fig_T_sample_2}) are added over the next three iterations ($k=2$ to $4$, details are provided in SI Section \ref{SI:TLCMs}), reducing $\Delta$ to $2.28\%$ at $k=4$ and satisfying the stopping criterion. The resulting phase diagram is shown in Figure~\ref{fig_phase_diagram_T}\,(f). 
The results show that the phase boundaries predicted by the AMFK framework generally agree with those obtained from uniform grid SCFT calculations, although local deviations remain along the Dia-Squ boundary. The free energy difference between the Dia and Squ phases is less than \(10^{-4}\), making their phase boundary particularly sensitive to surrogate prediction errors. To correct these local deviations, we select background points near the isolated phase points and the phase boundary that have not yet been sampled for the Dia or Squ phase and perform the corresponding SCFT calculations. This correction requires $34$ additional SCFT samples, yielding the corrected phase diagram shown in Figure~\ref{fig_phase_diagram_T}\,(g). 
Including the $580$ samples used by AMFK, the complete procedure uses $614$ SCFT samples (Table~\ref{tab:offline_online_err}) to obtain a phase diagram consistent with that obtained using $3348$ SCFT calculations in the uniform grid method~\cite{he2024theory}, reducing the number of SCFT calculations by approximately $81.66\%$.

To compare the computational costs of different local correction strategies, we also examine further AMFK refinement of the phase diagram shown in Figure~\ref{fig_phase_diagram_T}\,(f). Specifically, we lower the stopping threshold to $\epsilon=2\%$ and select sensitive parameter subregions covering the isolated phase points and local boundary irregularities, then continue adaptive sampling and local surrogate model updates. However, even after performing SCFT calculations at all remaining unsampled background points within these subregions and incorporating the resulting data into the surrogate models, the phase boundary predictions remain insufficiently accurate (Figure~\ref{fig:comparison}\,(b)). 
We therefore reduce the background grid spacing to $0.005$ within these subregions and continue adaptive sampling and surrogate updates. A total of $312$ additional training samples is required to obtain a Dia-Squ boundary that agrees closely with the uniform grid SCFT reference (Figure~\ref{fig:comparison}\,(c)). This comparison shows that, for the local boundary correction considered here, direct comparison of SCFT free energies requires fewer additional SCFT calculations and is therefore adopted to obtain the final phase diagram.

\begin{table*}[!t]
\centering
\caption{
Comparison of the numbers of SCFT calculations and wall-clock times required to construct the TLCM phase diagram using AMFK and uniform grid SCFT. The reported AMFK counts and times include $34$ additional SCFT calculations for local correction of the Dia-Squ boundary, with the computation time reported separately for the offline and online stages.
}
\label{tab:offline_online_err}
\begin{tabular}{lccccc}
\toprule
Phase
& $\mathrm{NUM}_{\text{AMFK}}$
& $\mathrm{NUM}_{\text{SCFT}}$
& AMFK offline (s)
& AMFK online (s)
& SCFT (s) \\
\midrule
Squ         & 117 & 372 & $2.10 \times 10^{6}$ & $1.26 \times 10^{0}~~$ & $6.67 \times 10^{6}$ \\
Sme         & 85  & 372 & $1.41 \times 10^{6}$ & $1.94 \times 10^{0}~~$ & $5.74 \times 10^{6}$ \\
Tri         & 46  & 372 & $5.75 \times 10^{5}$ & $9.69 \times 10^{-1}$ & $4.65 \times 10^{6}$ \\
Hex         & 86  & 372 & $1.54 \times 10^{6}$ & $1.01 \times 10^{0}~~$ & $6.67 \times 10^{6}$ \\
Pen         & 48  & 372 & $7.53 \times 10^{5}$ & $6.22 \times 10^{-1}$ & $6.51 \times 10^{6}$ \\
Hex$_{8}$   & 32  & 372 & $5.60 \times 10^{5}$ & $8.09 \times 10^{-1}$ & $6.51 \times 10^{6}$ \\
D-Pen       & 62  & 372 & $1.01 \times 10^{6}$ & $8.27 \times 10^{-1}$ & $6.05 \times 10^{6}$ \\
Dia         & 115 & 372 & $1.54 \times 10^{6}$ & $9.25 \times 10^{-1}$ & $4.96 \times 10^{6}$ \\
Hex$_{10}$  & 23  & 372 & $4.03 \times 10^{5}$ & $4.30 \times 10^{-1}$ & $6.82 \times 10^{6}$ \\
\midrule
Total       & 614 & 3348 & $9.89 \times 10^{6}$ & $8.78 \times 10^{0}~~$ & $5.46 \times 10^{7}$ \\
\bottomrule
\end{tabular}
\end{table*}

\subsection{Accuracy of AMFK for Phase Diagram Prediction}
\begin{figure}[!htb]
  \centering
  \includegraphics[width=\linewidth]{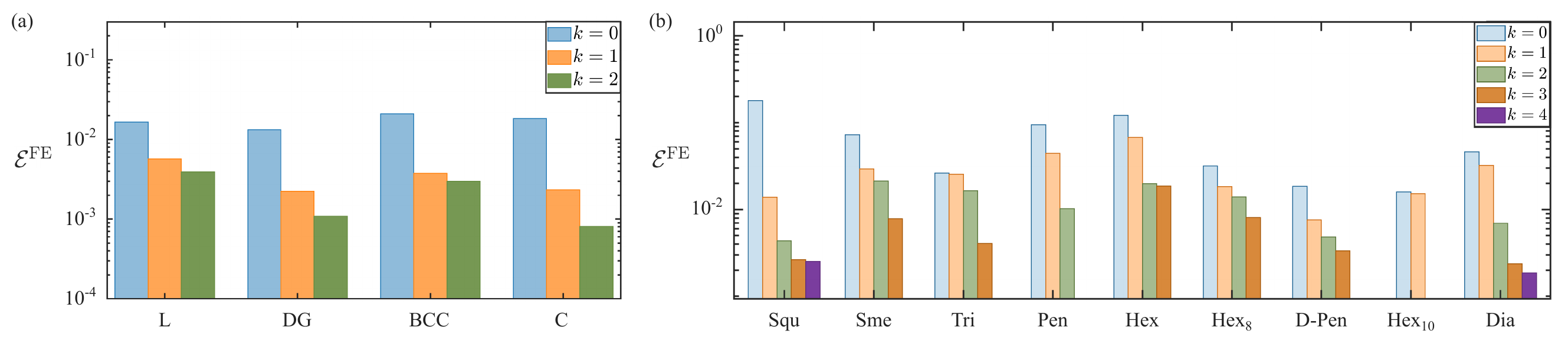}
  \caption{
  Evolution of the free energy error $\mathcal{E}^{\mathrm{FE}}$ (Equation~\eqref{eq:free_energy_error}) for each candidate phase. For each candidate phase, $10$ test points are randomly selected from the sensitive parameter subregions involved in its last surrogate model update, excluding all training points for that candidate phase. The corresponding SCFT free energies at these test points serve as reference values for calculating $\mathcal{E}^{\mathrm{FE}}$. (a) Flexible AB diblock copolymer. (b) TLCMs.}

  \label{fig_AB_error}
\end{figure}

\hzj{The results in the previous section show that the phase boundaries predicted by AMFK agree well with the SCFT results, demonstrating the effectiveness of the method for phase diagram prediction. To further examine the role of local updates in phase boundary prediction, we analyze the free energy errors $\mathcal E^{\mathrm{FE}}$ of each candidate phase at each AMFK iteration using Equation~\eqref{eq:free_energy_error} for the flexible AB diblock copolymer and TLCM systems. For each candidate phase, we randomly select $10$ test points from the sensitive parameter subregions involved in its last surrogate model update, excluding all training points.} As shown in Figure~\ref{fig_AB_error}\,(a) and (b), the free energy errors of the candidate phases in both systems generally decrease with successive iterations, indicating that the AMFK method effectively improves the free energy prediction accuracy of the surrogate models. To examine whether this trend is affected by the selection of test samples, \(10\), \(15\), and \(20\) test samples excluded from the training set are randomly selected for each candidate phase of the flexible AB diblock copolymer system. For each sample size, the random selection is independently repeated three times. The results in all cases show that the free energy error $\mathcal E^{\mathrm{FE}}$ generally decreases with successive iterations (Figure~\ref{fig_ABmultitest}). This improvement is achieved by using weighted sampling to add targeted SCFT samples within the sensitive parameter subregions and update the local MFK surrogate models, thereby improving the accuracy of free energy predictions near the phase boundaries, which leads to more accurate phase boundary predictions. 

As shown in Figure~\ref{fig_AB_error}, the free energy errors $\mathcal E^{\mathrm{FE}}$ are generally lower for the flexible AB diblock copolymer system than for the TLCM system at $k=0$. The higher prediction accuracy may reduce the need for subsequent AMFK corrections, which may explain why the flexible AB diblock copolymer system requires only two iterations to satisfy the stopping threshold $\epsilon$, whereas the TLCM system requires four.
In particular, the free energy errors for the Dia and Squ phases decrease more slowly at $k=4$, motivating targeted SCFT calculations to further update their phase boundary. These results show that successive AMFK iterations progressively stabilize the predicted phase diagrams and improve the accuracy of the free energy surrogate models. The stopping threshold $\epsilon$ determines whether to terminate the iterations, while trends in free energy errors help guide the choice between further AMFK iterations and SCFT correction of local phase boundaries, balancing prediction accuracy and computational cost.

\subsection{Effects of Surrogate Modeling and Sampling Strategies}
\begin{figure}[!htb]
  \centering
  \includegraphics[width=\linewidth]{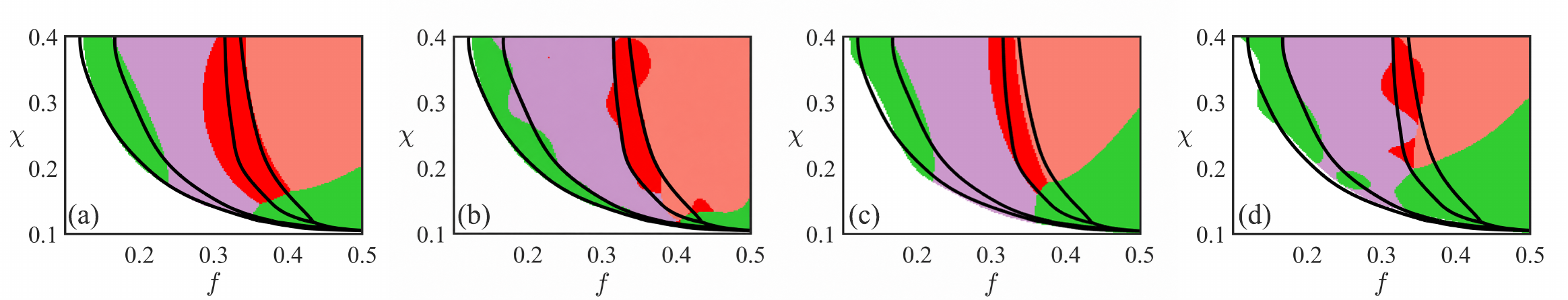}
  \caption{Effects of gPC and MFK surrogate models and sampling strategies on phase diagram prediction for flexible AB diblock copolymer. (a) gPC and (b) MFK phase diagram predictions using the same converged free energy data obtained from the 199 SCFT calculations used by AMFK. (c) gPC prediction using Smolyak sparse-grid sampling, where 53 points are selected for each phase based on level-4 sparse-grid collocation. 
(d) MFK prediction using maximin sampling, where 50 points are selected for each phase. The solid black lines denote the SCFT phase boundaries used as the reference. }
  \label{fig_ablation}
\end{figure}

To evaluate the effect of adaptive local surrogate model updates within AMFK, global gPC and global MFK free energy surrogate models are constructed for the flexible AB diblock copolymer system using the same $199$ SCFT samples as AMFK. As shown in Figure~\ref{fig_ablation}\,(a), the global gPC surrogate model captures some trends in the phase diagram, whereas its predicted phase boundaries deviate noticeably from the SCFT reference boundaries. These deviations may result from the limited accuracy of the finite-order global polynomial expansion in predicting candidate phase free energies. Compared with the global gPC surrogate model, the global MFK surrogate model improves phase diagram prediction, while its accuracy remains insufficient near phase boundaries, leading to noticeable local boundary deviations (Figure~\ref{fig_ablation}\,(b)). 

To evaluate the effect of sampling strategies on phase diagram prediction accuracy of flexible AB diblock copolymer, we use commonly adopted sparse collocation sampling based on a fourth-order polynomial expansion for the gPC model and maximin distance sampling for the MFK model, selecting $53$ and $50$ training samples for each candidate phase, respectively. 
The total number of training samples for the two surrogate models is comparable to that used by the AMFK framework. The order-disorder boundary is again determined using the bisection method.
Comparing Figure~\ref{fig_ablation}\,(a) with (c) and (b) with (d) shows that adjusting the sampling strategy does not substantially improve the phase diagram prediction accuracy.
This may be because gPC is limited by the approximation capacity of finite-order global polynomials, while the maximin distance sampling used for MFK lacks targeted sampling near phase boundaries, making it difficult to predict phase boundaries accurately.

The two sets of comparative experiments for the flexible AB diblock copolymer system show that using different global surrogate models or sampling strategies yields limited improvement in phase diagram prediction accuracy with comparable numbers of samples. In contrast, AMFK achieves more accurate phase diagram predictions (Figure~\ref{fig_phase_diagram_AB}\,(d)) through weighted sampling and local surrogate model updates within the selected sensitive parameter subregions. The corresponding comparisons of global surrogate models and sampling strategies for the TLCM system also support this conclusion, as shown in Figure~\ref{fig_Tablation}.

\section{Conclusion}
In summary, we propose a data-driven AMFK method to construct free energy surrogate models for the rapid prediction of phase diagrams with adaptively improved accuracy. The framework employs gPC to capture the overall trend of the free energy surface, and updates a local MFK surrogate model within sensitive parameter subdomains through adaptive SCFT sampling, thereby improving the prediction accuracy of the free energy in the phase boundary regions. 
This enables accurate phase diagram prediction while reducing the demand for SCFT calculations. Applied to flexible AB diblock copolymers and TLCMs, the AMFK framework predicts phase diagrams that agree with uniform grid SCFT results, with additional local boundary correction applied to the TLCM system. The total number of SCFT calculations, including those used for the TLCM boundary correction, is less than $19\%$ of that required by the uniform grid method for each system. Free energy error analysis further quantitatively demonstrates that the predictive accuracy of the surrogate models progressively improves during adaptive updating within the sensitive parameter subregions involved in their final updates.
Comparative studies show the effectiveness of the proposed sensitive subregion identification, sampling strategies, and local surrogate model correction within the AMFK framework. Because the method is built on free energy data generated by theoretical models and does not depend on the specific form of the underlying free energy functional, it can be extended to other computationally expensive theoretical models and complex systems for phase diagram prediction.

\section*{Associated content}
\subsection*{Supporting Information}

	\begin{itemize}
		\item  Criterion for determining the order-disorder (ordered-nematic) phase boundary, Coordinates of the initial Smolyak sparse-grid samples, SCFT model for flexible AB diblock copolymers, Supplementary results for flexible AB diblock copolymers, SCFT model for TLCMs, Supplementary results for TLCMs, Figures~\ref{fig_landidateAB}--\ref{fig:comparison} and Tables~\ref{table_ab_sample}--\ref{table_T_sample} (PDF).
	\end{itemize}

\section*{Notes}
The authors declare no competing financial interest.

\printbibliography

\clearpage
\begin{refsection}
\renewcommand{\bM}{\mathbf{M}}
\setcounter{section}{0}\renewcommand{\thesection}{S\arabic{section}}\renewcommand{\theHsection}{SI.\arabic{section}}
\setcounter{figure}{0}\renewcommand{\thefigure}{S\arabic{figure}}\renewcommand{\theHfigure}{SI.\arabic{figure}}
\setcounter{table}{0}\renewcommand{\thetable}{S\arabic{table}}\renewcommand{\theHtable}{SI.\arabic{table}}
\setcounter{equation}{0}\renewcommand{\theequation}{S\arabic{equation}}\renewcommand{\theHequation}{SI.\arabic{equation}}
\begin{center}
{\LARGE Supporting Information: Data-Driven Adaptive Multi-Fidelity Free Energy Modeling for Polymeric Phase Diagram Prediction\par}
\vspace{1.5em}
{\large\lineskip .5em\SIauthors\par}
\end{center}
\vspace{1.5em}

\setlength{\parindent}{2em}
\noindent
The Supporting Information includes:\\

\ref{SI:phaseboundary} Criterion for Determining the Order-Disorder (Ordered-Nematic) Phase Boundary

\ref{SI:Smolyak} Coordinates of the Initial Smolyak Sparse-grid Samples

\ref{SCFT:AB}  SCFT Model for Flexible AB Diblock Copolymers

\ref{SI:ABdiblock} Supplementary Results for Flexible AB Diblock Copolymers

\ref{SCFT:TLCMs}  SCFT Model for TLCMs

\ref{SI:TLCMs} Supplementary Results for TLCMs

\begin{figure}[H]
        	\centering
	\begin{minipage}{0.8\textwidth} 
		\includegraphics[width=1\textwidth]{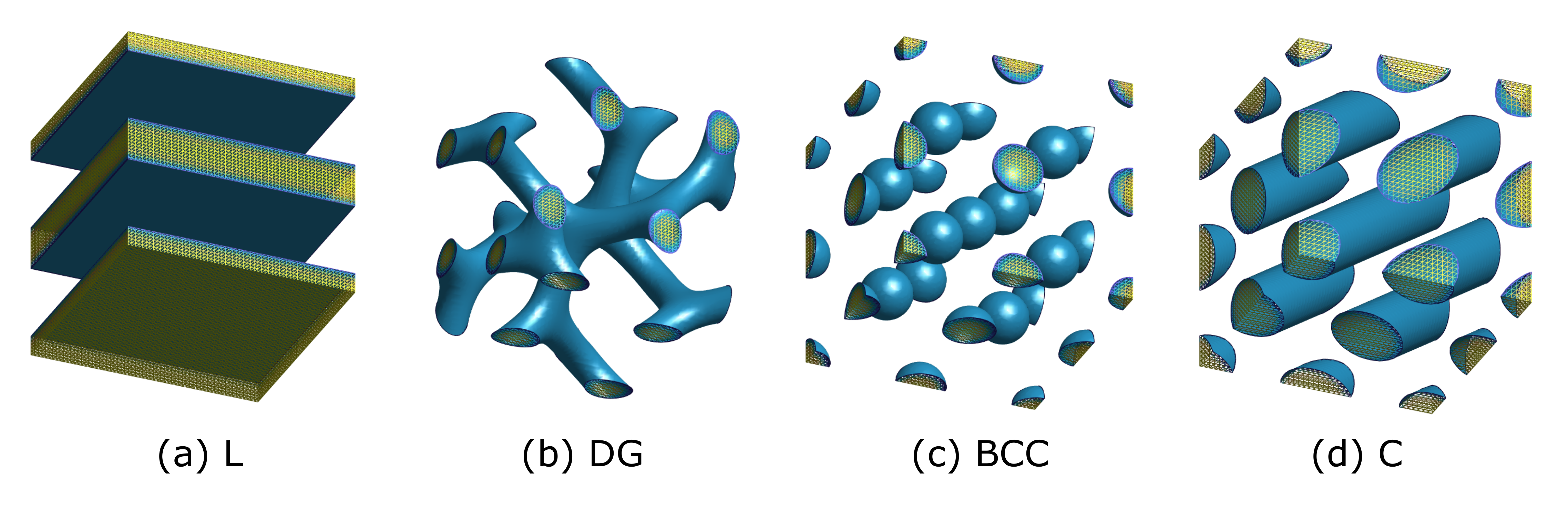}
		\caption{Candidate phases of flexible AB diblock copolymers including (a) lamellar (L), (b) double gyroid (DG), (c) body-centered-cubic spherical (BCC), and (d) cylindrical (C) structures. }
		\label{fig_landidateAB}
	\end{minipage}
\end{figure}

\begin{figure}[!htbp]
	\centering
	\includegraphics[width=0.30\linewidth]{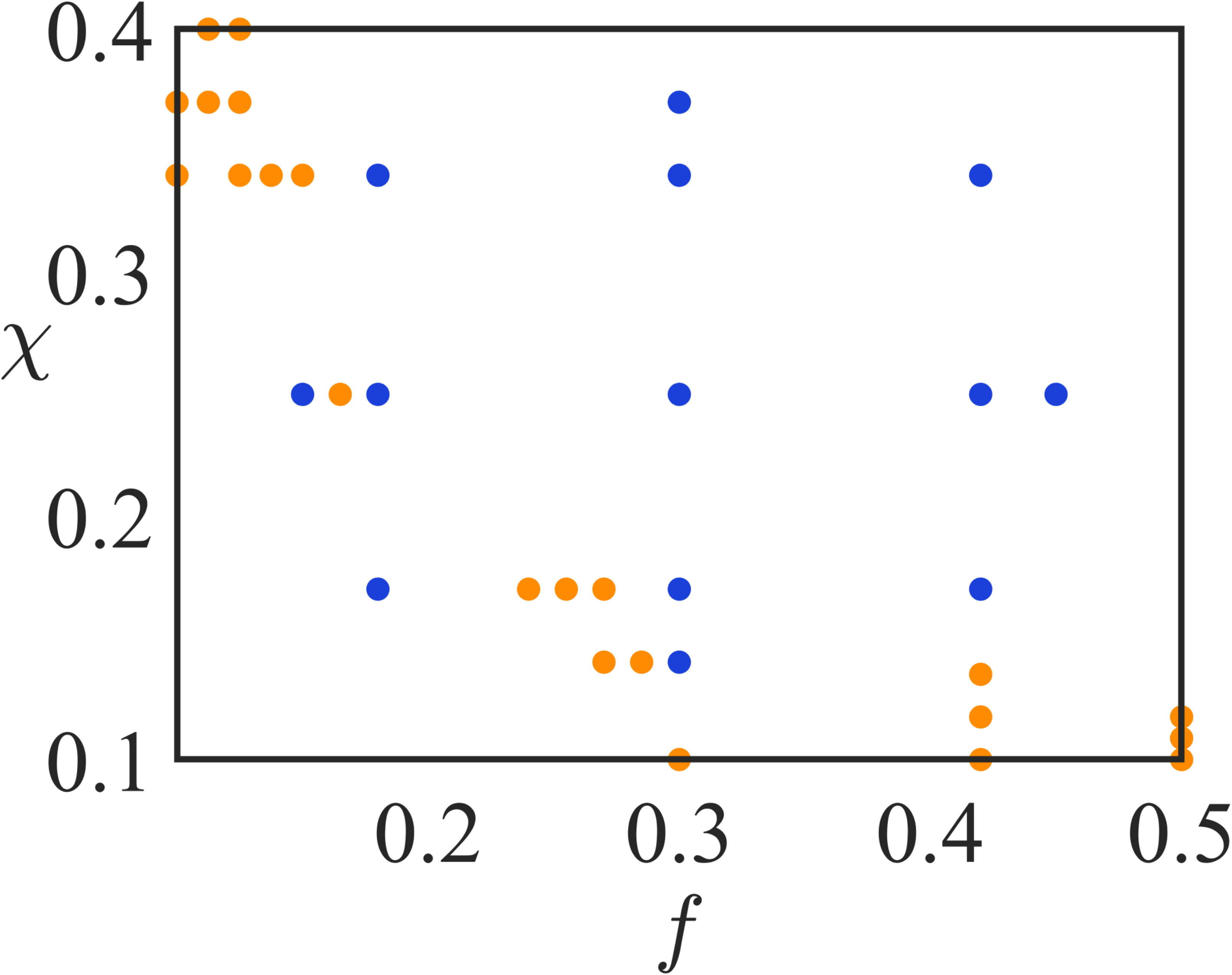}
	\caption{  
      Distribution of the $13$ initial sampling locations (blue dots) and the $23$ sampling locations selected during the bisection search for the order-disorder boundary (orange dots) in the flexible AB diblock copolymer system.
}
	\label{fig_AB_sample_iter0}
\end{figure}

\begin{figure}[H]
	\centering
	\includegraphics[width=0.9\linewidth]{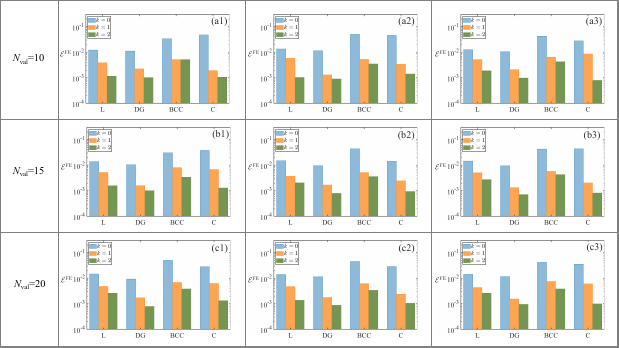}
	\caption{
		Evolution of the free energy error $\mathcal E^{\mathrm{FE}}$ (Equation (\ref{eq:free_energy_error})) for the four candidate phases of the flexible AB diblock copolymer system across successive AMFK iterations. $\mathcal E^{\mathrm{FE}}$ is calculated against SCFT free energies at test points randomly selected from the final sensitive parameter subregions, excluding all training points. (a1)-(a3), (b1)-(b3), and (c1)-(c3) correspond to $10$, $15$, and $20$ test points per candidate phase, respectively, with three independently sampled test sets for each sample size.
	}
	\label{fig_ABmultitest}
\end{figure}

\begin{figure}[H]
	\centering\includegraphics[width=0.56\linewidth]{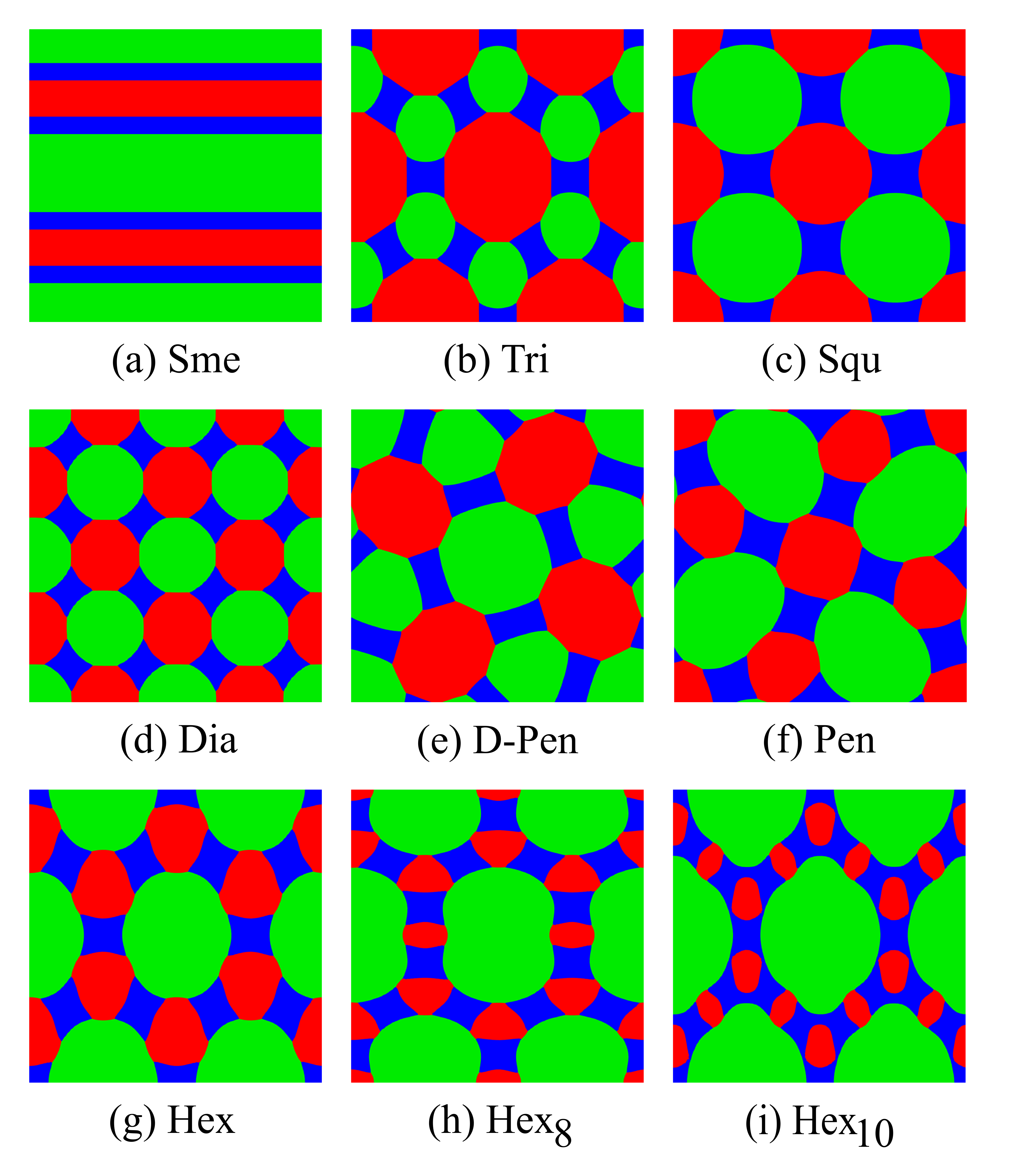}
	\caption{ Candidate phases for TLCMs including (a) Smectic (Sme); (b) Triangle (Tri); (c) Square (Squ); (d) Diamond (Dia); (e) Dual-Pentagon (D-Pen); (f) Pentagon (Pen); (g) Hexagon (Hex); (h) Hex$_{8}$; (i) Hex$_{10}$.}
	\label{fig_landidateTshaped}
\end{figure}

\begin{figure}[H]
	\centering
	\includegraphics[width=\linewidth]{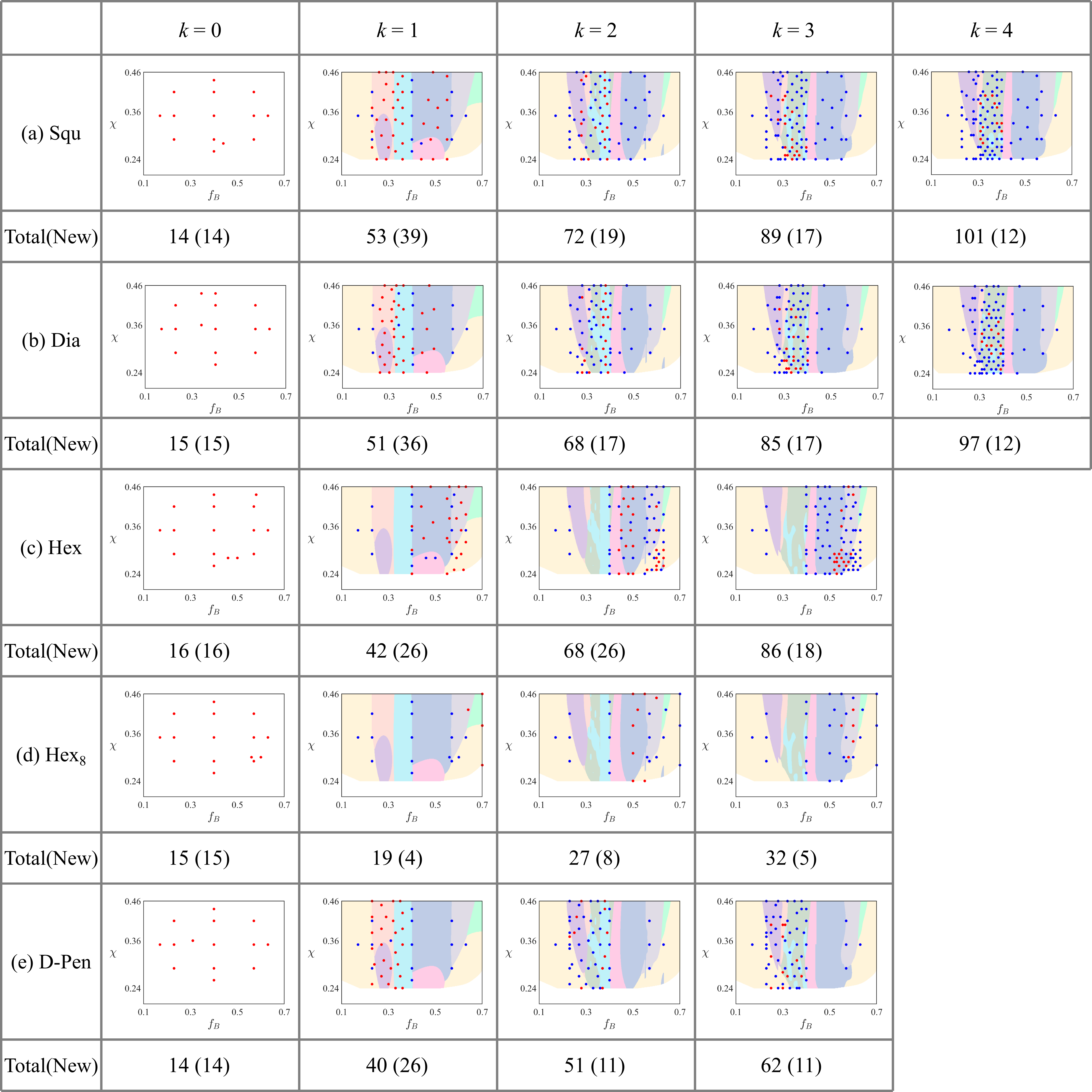}
	\caption{Distributions of training sample points for the Squ, Dia, Hex, Hex$_8$, and D-Pen phases during adaptive construction of the TLCM phase diagram. Red and blue dots indicate newly added and previous samples, respectively; ``Total (New)'' gives the total and newly added sample counts.  Samples used to locate the ordered-nematic boundary by bisection are neither plotted nor included in the sample counts.}
	\label{fig_T_sample_1}
\end{figure}

\begin{figure}[H]
	\centering
	\includegraphics[width=0.82\linewidth]{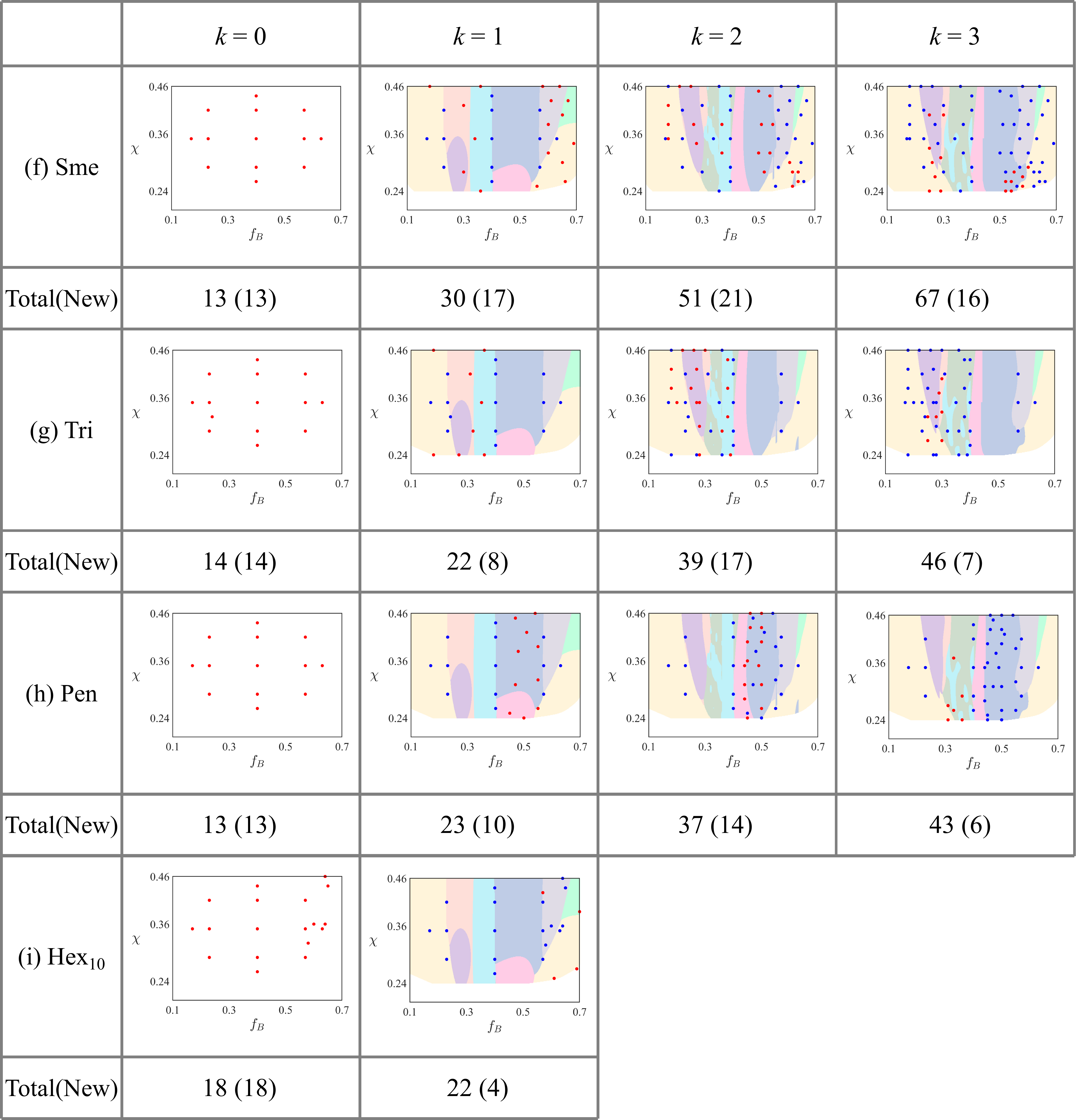}
	\caption{ Distributions of training sample points for the Sme, Tri, Pen, and Hex$_{10}$ phases at each adaptive iteration during the construction of the TLCM phase diagram using the AMFK method. Red and blue dots indicate newly added and previous samples, respectively. ``Total (New)'' represents the total and newly added sample counts. Samples used to locate the ordered-nematic boundary by bisection are neither plotted nor included in the sample counts.}
	\label{fig_T_sample_2}
\end{figure}

\begin{figure}[H]
	\centering
	\includegraphics[width=0.30\linewidth]{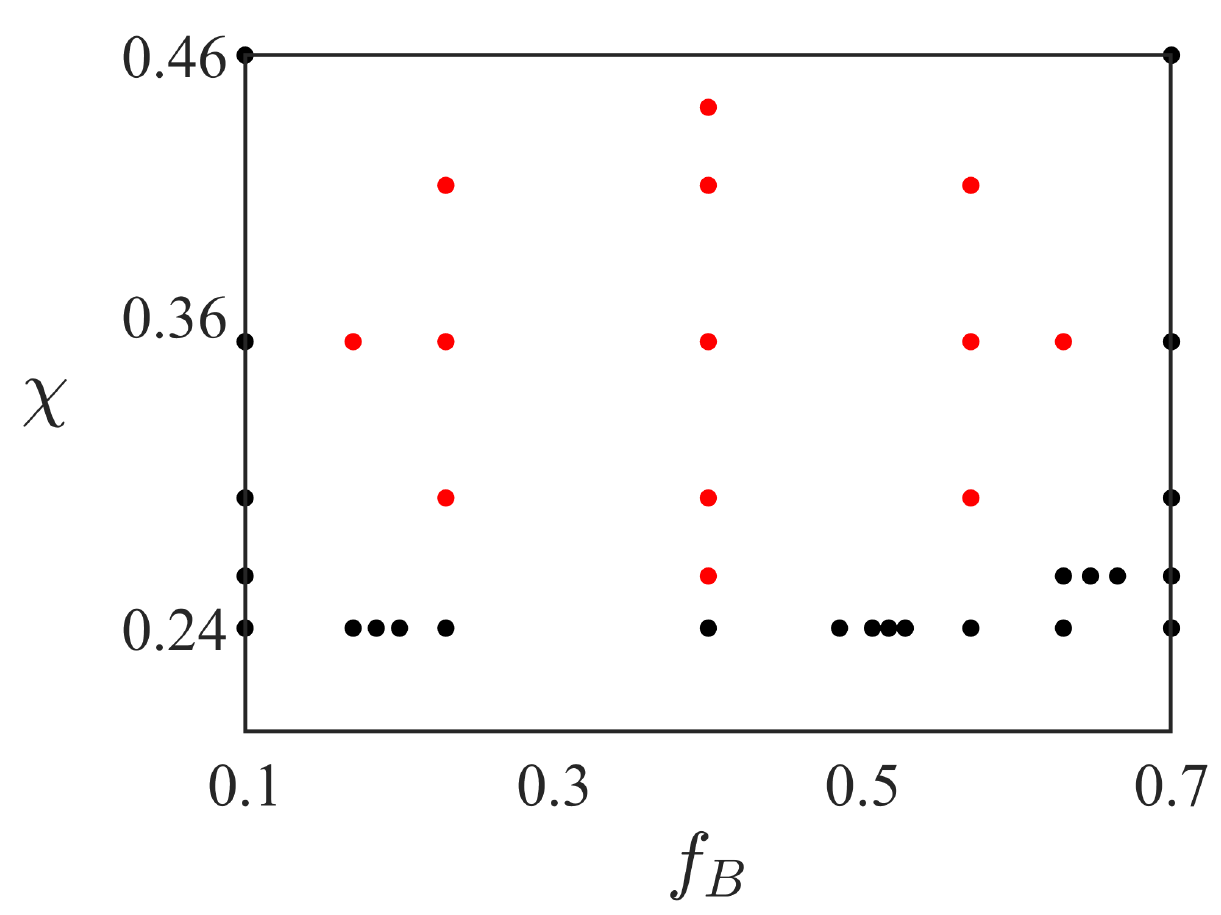}
	\caption{ 
    Distribution of the $13$ initial sampling locations (red dots) and the $24$ sampling locations selected during the bisection search for the ordered-nematic boundary (black dots) in the TLCM system.
}
	\label{fig_T_sample_iter0}
\end{figure}

\begin{figure}[H]
	\centering
	\includegraphics[width=\linewidth]{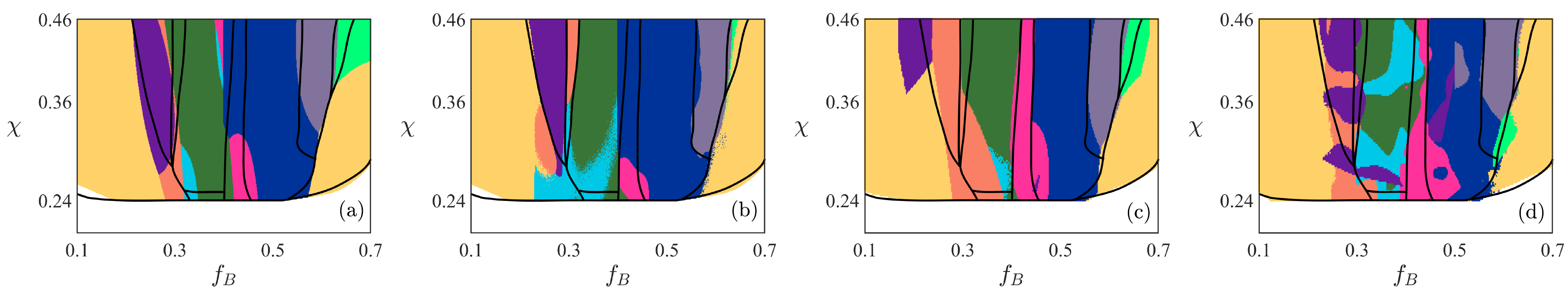}
	\caption{ Effects of gPC and MFK surrogate models and sampling strategies on phase diagram prediction for the TLCM system. (a) gPC and (b) MFK phase diagram prediction using the same \(614\) SCFT samples obtained through the AMFK procedure and subsequent local correction, including \(34\) targeted SCFT samples for local correction of the Dia-Squ phase boundary. (c) gPC prediction using sparse grid sampling, where 89 points are selected for each phase based on level-5 sparse-grid collocation.  
		(d) MFK prediction using maximin sampling, where 67 points are selected for each phase. The solid black lines denote the SCFT phase boundaries used as the reference.}
	\label{fig_Tablation}
\end{figure}

Figures \ref{fig_landidateAB}-\ref{fig:comparison}

Tables \ref{table_ab_sample}-\ref{table_T_sample}

\newpage

\section{Criterion for Determining the Order-Disorder (Ordered-Nematic) Phase Boundary}
\label{SI:phaseboundary}

This section introduces a bisection method based on the available SCFT training samples to locate the order-disorder and ordered-nematic phase boundaries in the two-dimensional $\xi_1$-$\xi_2$ parameter space. At each selected parameter point, the gPC surrogate models first predict the free energies of all candidate ordered phases, and the phase with the lowest predicted free energy is selected for SCFT calculation. The resulting SCFT free energy is then compared with that of the disordered or nematic phase to determine whether the parameter point lies in the ordered or disordered (nematic) region. The specific procedure is as follows:

(1) When the training samples include both ordered and disordered (nematic) points:

(1.1) For a fixed value of \(\xi_j\), if both ordered and disordered (nematic) points are found along the \(\xi_i\) direction, with \(i,j\in\{1,2\}\) and $i\ne j$, a bracketing interval is constructed and refined by bisection. At each midpoint, the same free energy criterion is applied to determine its label, and the endpoint with the same label is replaced by the midpoint. The bisection process terminates when
\begin{equation*}
	| \xi_{i,\mathrm{ord}} - \xi_{i,\mathrm{dis}} | < \epsilon_{\mathrm{bis}},
\end{equation*}
after which the midpoint of the bracketing interval is taken as the estimated boundary point. Here, $\epsilon_{\mathrm{bis}}$ denotes the bisection tolerance, set to $0.02$ in the original, unnormalized parameter coordinates in this work, and $\xi_{i,\mathrm{ord}}$ and $\xi_{i,\mathrm{dis}}$ denote the coordinates of the ordered and disordered (nematic) endpoints, respectively.

(1.2) If all sample locations along the \(\xi_i\) direction at a fixed value of \(\xi_j\) are labeled as ordered points, the sample closest to the lower or upper endpoint of the \(\xi_i\) interval is selected as the reference point. Neighboring disordered (nematic) sample points are considered in order of increasing distance and projected onto the line at the fixed value of $\xi_j$ for SCFT calculations. Each projected point is labeled using the same free energy criterion. If a projected point is still labeled as ordered, the next projected location is tested. Once a disordered (nematic) point is found, it forms a bracketing interval with the reference ordered point, and the procedure returns to Step (1.1). If a bracketing interval is still not found, an SCFT calculation is performed directly at the parameter endpoint, and the resulting point is labeled using the same criterion.

(2) When the training samples contain no disordered (nematic) points, a search for such points is initiated from the boundaries (upper and lower limits) of the parameter space. Each search point is labeled using the same free energy criterion. If a disordered (nematic) point is detected, the procedure returns to Step (1).

(3) The order-disorder (ordered-nematic) phase boundary curve is constructed by connecting all the obtained boundary points using piecewise cubic Hermite interpolation (PCHIP). This method preserves local monotonicity in the boundary-point data and reduces interpolation-induced oscillations.

\section{Coordinates of the Initial Smolyak Sparse-grid Samples}
\label{SI:Smolyak}
In the AMFK framework, the initial high-fidelity sampling points are generated using a level-2 Smolyak sparse grid based on Gauss--Legendre quadrature nodes over
$\bm{\xi}=(\xi_1,\xi_2)\in [a_1,a_2]\times[b_1,b_2]$.
Let $\bm{\alpha}=(\alpha_1,\alpha_2)$ denote the level multi-index associated with the $\xi_1$- and $\xi_2$-directions. For the two-dimensional level-2 construction,
\begin{equation}
    \mathcal{A}_{2,2}
    =
    \{\bm{\alpha}\in\mathbb{N}_0^2:\alpha_1+\alpha_2\leq 2\}
    =
    \{(0,0),(1,0),(0,1),(2,0),(0,2),(1,1)\}.
    \label{eq:smo_l}
\end{equation}
For the level-2 construction, the one-dimensional Gauss--Legendre rules at levels $\alpha=0,1,2$ contain $m(\alpha)=\alpha+1$ nodes, respectively. Thus, $m(0)=1$, $m(1)=2$, and $m(2)=3$.
Using $\mathcal{A}_{2,2}$ (see Equation~\ref{eq:smo_l}),
the total number of distinct sparse-grid points is,
\[
\begin{aligned}
N_{\mathrm{SG}}
&=
\left|
\bigcup_{\bm{\alpha}\in\mathcal{A}_{2,2}}
\left(
G_{\alpha_1+1}\times G_{\alpha_2+1}
\right)
\right|\\
&=
m(0)^2+2m(0)m(1)
+2[m(2)-m(0)]m(0)+m(1)^2\\
&=13,
\end{aligned}
\]
where $G_i$ denotes the set of nodes of the $i$-point
Gauss--Legendre quadrature rule, and $|\cdot|$ denotes
set cardinality.
Therefore, the level-2 Smolyak sparse grid provides 13 initial sampling points.

To specify the locations of the initial sampling points, we first define
$A_0$ and $B_0$ as the centers of the parameter intervals in the
$\xi_1$- and $\xi_2$-directions, respectively, and define $h_a$ and $h_b$
as the corresponding half-widths:
\[
A_0=\frac{a_1+a_2}{2},\qquad h_a=\frac{a_2-a_1}{2},
\qquad
B_0=\frac{b_1+b_2}{2},\qquad h_b=\frac{b_2-b_1}{2}.
\]
Since the input variables are mapped onto the reference interval $[-1,1]$ and
are assumed to be uniformly distributed, Legendre polynomials are used as the
gPC basis functions \cite{xiu2002wiener,xiu2003modeling}.
Let $\mathcal X_l$ denote the union of the one-dimensional Gauss--Legendre quadrature nodes up to level $l$ on the reference interval $[-1,1]$. For $l=0,1,2$, we write,
\[
\mathcal X_0=\{0\},\qquad
\mathcal X_1=\{-c_1,0,c_1\},\qquad
\mathcal X_2=\{-c_2,-c_1,0,c_1,c_2\},
\]
where $c_1$ and $c_2$ are the positive reference-node locations satisfying $0<c_1<c_2\leq 1$.
In this work, the Gauss--Legendre quadrature nodes are generated using the \texttt{knots\_uniform} function with the \texttt{lev2knots\_lin} level-to-knots mapping in the MATLAB Sparse Grids Kit. For the level-2 construction, the reference-node locations are given by $c_1=1/\sqrt{3}$ and $c_2=\sqrt{3/5}$.

For a reference point $(s,t)\in[-1,1]^2$, where $s$ and $t$ denote the
reference coordinates corresponding to the $\xi_1$- and $\xi_2$-directions,
respectively, the affine mapping to the physical parameter domain is,
\[
T(s,t)
=
\left(
A_0+h_a s,\,
B_0+h_b t
\right).
\]
The corresponding 13 reference sparse-grid points are,
\[
\widehat{\Xi}_{\mathrm{train}}^0
=
\{(0,0),(\pm c_1,0),(0,\pm c_1),
(\pm c_2,0),(0,\pm c_2),(\pm c_1,\pm c_1)\}.
\]
Mapping these reference points by $T$ gives the 13 initial sampling points in
$[a_1,a_2]\times[b_1,b_2]$:
\[
\begin{aligned}
    \Xi_{\mathrm{train}}^0
    =
    T(\widehat{\Xi}_{\mathrm{train}}^0)
    =
    \{&
    (A_0,B_0),\,
    (A_0\pm c_1h_a,B_0),\,
    (A_0,B_0\pm c_1h_b),\\
    &
    (A_0\pm c_2h_a,B_0),\,
    (A_0,B_0\pm c_2h_b),\,
    (A_0\pm c_1h_a,B_0\pm c_1h_b)
    \},
\end{aligned}
\]
where $(\pm c_1,\pm c_1)$ and
$(A_0\pm c_1h_a,B_0\pm c_1h_b)$ denote the four possible sign combinations.
The same sparse-grid construction is used for higher-level sampling experiments, yielding 53 and 89 distinct sampling points for the level-4 and level-5 Smolyak sparse grids, respectively.

\section{ SCFT Model for Flexible AB Diblock Copolymers}
\label{SCFT:AB}
The system with volume $V$ contains $n$ monodisperse chains of AB 
diblock copolymers ({Figure~\ref{fig_phase_diagram_AB}\,(a)}) with total degree of polymerization $N$ and composition $f$ of $A$ blocks. The copolymer chains 
are described by the Gaussian chain model. 
Interactions between the $A$ and $B$ monomers are 
characterized by the Flory-Huggins parameter $\chi$. Following a standard field-theoretic framework, we derive the free energy functional $F$ of the above system in units of thermal energy $k_{\mathrm{B}}T$ written as, 
\begin{equation}
\begin{aligned}
\frac{F}{nk_{\mathrm{B}}T}=&\frac{1}{V}\int \bigg(\chi N \scdens_{A}(\scx)\scdens_{B}(\scx) -\omega_{A}(\scx)\scdens_{A}(\scx)-\omega_{B}(\scx)\scdens_{B}(\scx)
-\bar{\xi}(\scx) \big[1-\scdens_{A}(\scx)-\scdens_{B}(\scx) \big] \bigg) d\scx -\ln Q,
\label{H1}
\end{aligned}
\end{equation} 
where $\scdens_{A}(\scx)$ and $\scdens_{B}(\scx)$ are the monomer densities of the $A$ and $B$ blocks, respectively. The Lagrange 
multiplier $\bar{\xi}(\scx)$ is used to enforce the incompressibility condition. 
$Q$ is the partition function of a single chain, expressed as,
\begin{align}
Q=\frac{1}{V}\int q_{\scidx}(\scx,s)q^{\dagger}_{\scidx}(\scx,s)~d\scx, 
\label{Q}	
\end{align}
where $q_{\scidx}(\scx,s)$ and $q_{\scidx}^{\dagger}(\scx,s)$ ($\scidx \in A,\,B$) are flexible propagators. The flexible forward propagator $q_{\scidx}(\scx,s)$ describes the statistical weight of finding the $s$-th segment at spatial position $\scx$ under the mean field $\omega_{\scidx}(\scx)$, with $s$ increasing from $0$ to $f$ for the A block and from $f$ to $1$ for the B block. Similarly, the flexible backward propagator $q_{\scidx}^{\dagger}(\scx,s)$ describes propagation in the reverse direction, from $f$ to $0$ for the $A$ block and from $1$ to $f$ for the $B$ block. 
Both the $q_{\scidx}(\scx,s)$ and $q_{\scidx}^{\dagger}(\scx,s)$ satisfy the modified diffusion equations (MDEs),
\begin{align}
\begin{split}
&\frac{\partial}{\partial s}q_{\scidx}(\scx,s) = \nabla_{\scx}^2q_{\scidx}(\scx,s)-
\omega_{\scidx}(\scx)q_{\scidx}(\scx,s),\\
 - &\frac{\partial}{\partial s}q_{\scidx}^{\dagger}(\scx,s) = \nabla_{\scx}^2q_{\scidx}^{\dagger}(\scx,s)-
		\omega_{\scidx}(\scx)q_{\scidx}^{\dagger}(\scx,s),
\end{split}
\label{SCFT:coilA}
\end{align}
with initial conditions $q_{A}(\scx,0)=q_{B}^{\dagger}(\scx,1)=1$, $q_{A}^{\dagger}(\scx,f)=q_{B}^{\dagger}(\scx,f)$, and $q_{B}(\scx,f)=q_{A}(\scx,f)$.
The free energy functional in Equation~\eqref{H1} yield the following SCFT equations:
\begin{align}
\begin{split}
\scdens_{A}(\scx)=&\frac{1}{Q}\int_{0}^{f}q_{A}(\scx,s)q^{\dagger}_{A}(\scx,s)~ds,\\
\scdens_{B}(\scx)=&\frac{1}{Q}\int_{f}^{1} q_{B}(\scx,s)q_{B}^\dagger(\scx,s)~ds,
\label{SCFT:phi}
\end{split}
\end{align}
\begin{align}
\begin{split}
&\scdens_{A}(\scx)+\scdens_{B}(\scx)-1=0,\\
&\omega_{A}(\scx) = \chi N \scdens_{B}(\scx)+\bar{\xi}(\scx),\\
&\omega_{B}(\scx) = \chi N \scdens_{A}(\scx) +\bar{\xi}(\scx).\\
\end{split}
\end{align}

For spatial direction, due to the periodic boundary conditions, we utilize high-precision pseudo-spectral methods~\cite{tzeremes2002efficient,rasmussen2002improved,jiang2010spectral}. In the contour direction, we employ a second-order operator splitting scheme~\cite{fredrickson2006equilibrium}. For contour integration, we choose the fourth-order composite Simpson's formula to treat contour integration~\cite{press2007numerical}. Additionally, in the process of finding system saddle points, we adopt a simple mixing iterative method~\cite{ceniceros2004numerical}. Each periodic structure has its optimal period, thus we have also optimized the computational domains for various ordered structures.
The details of SCFT calculations have been well-documented in previous studies~\cite{matsen2002standard,matsen2012effect,fredrickson2006equilibrium}. 

\section{Supplementary Results for Flexible AB Diblock Copolymers}
\label{SI:ABdiblock}

$\bullet$~\textbf{Local Surrogate Model Updates within Sensitive Parameter Subregions}

\begin{figure}[H]
	\centering
	\includegraphics[width=0.7\linewidth]{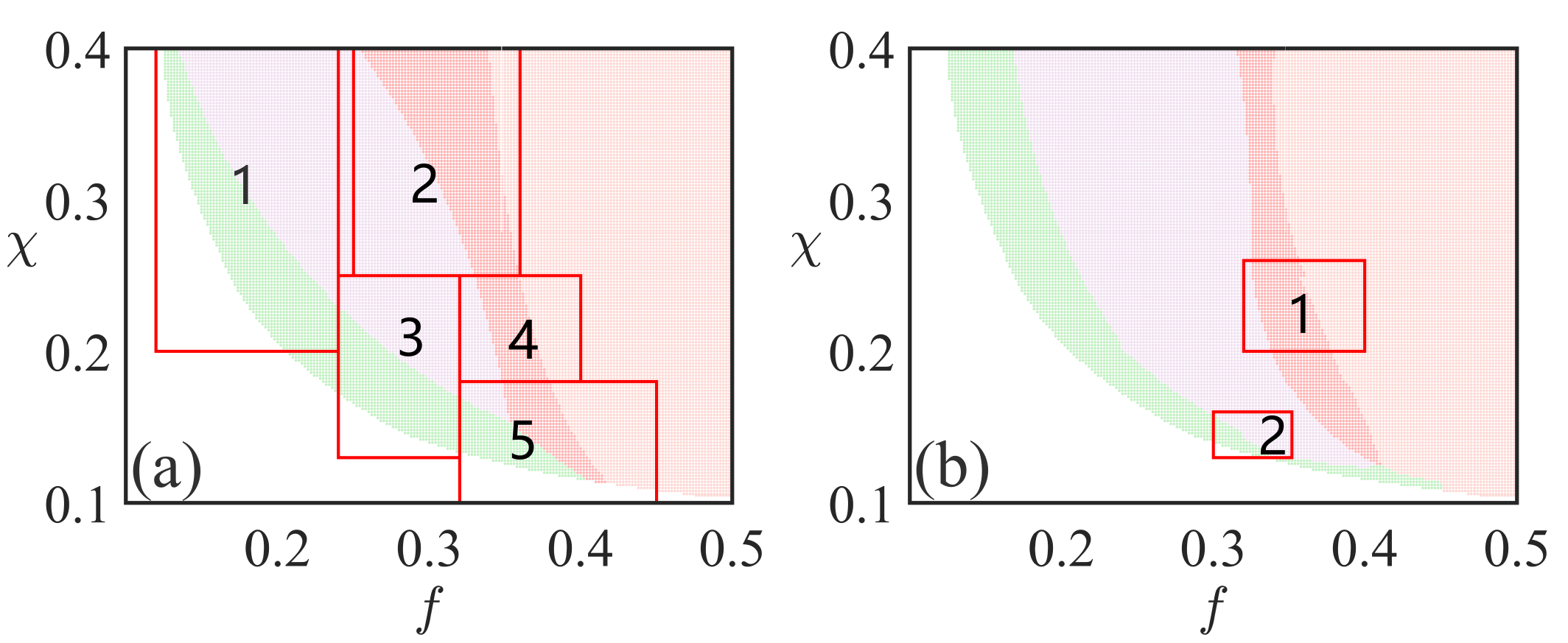}
	\caption{ 
		Red rectangles mark the sensitive parameter subregions identified when updating the phase diagram of the flexible AB diblock copolymer system using AMFK, with numbers denoting their indices. (a) $k=1$; (b) $k=2$.
	}
	\label{ABlocalarea}
\end{figure}

For the flexible AB diblock copolymer system, the sensitive parameter subregions identified during the phase diagram updates are highlighted by red rectangles in Figure~\ref{ABlocalarea}. 
The local surrogate model update criterion determines which candidate phases require surrogate model updates in each subregion. At $k=1$, five sensitive parameter subregions are selected based on phase boundary information (Figure~\ref{ABlocalarea}\,(a)). This choice of subregions is not unique. According to the update criterion, the free energy surrogate models are updated for the DG, BCC, and C phases in subregions 1 and 3, and for all four candidate phases in subregions 2, 4, and 5. At $k=2$, two sensitive parameter subregions are identified based on the local smoothness of the phase boundaries (Figure~\ref{ABlocalarea}\,(b)). The free energy surrogate models are updated for the L, DG, and C phases in subregion 1, and for the BCC and C phases in subregion 2.

\begin{table}[H]
	\centering
	\setlength{\tabcolsep}{10pt}
	\caption{
Number of new SCFT samples required for each candidate phase (the number of converged SCFT solutions) and phase label change rate $\Delta_k$ at each AMFK iteration for the flexible AB diblock copolymer system. The counts at $k=0$ correspond to initialization, whereas those at $k\geq1$ correspond to samples added during that iteration.
	}
	\label{table_ab_sample}
	\begin{tabular}{ccccccc}
		\toprule
		\diagbox{}
		{Phase} & L & DG & BCC & C & Total & $\Delta_k$  \\
		\midrule
		$k=0$  & 18 (14) & 13 (9) & 13 (8) & 31 (17)  & 75 (48) & \\
		$k=1$  & 18 (15) & 34 (29) & 28 (24) & 29 (27) & 109 (95) & 14.84\% \\
		$k=2$  & 3 (3)  & 3 (3)  & 3 (3)  & 6 (6) & 15 (15) & 0.43\% \\
		\bottomrule
	\end{tabular}
\end{table}

\begin{figure}[!htbp]
	\centering
	\includegraphics[width=0.9\linewidth]{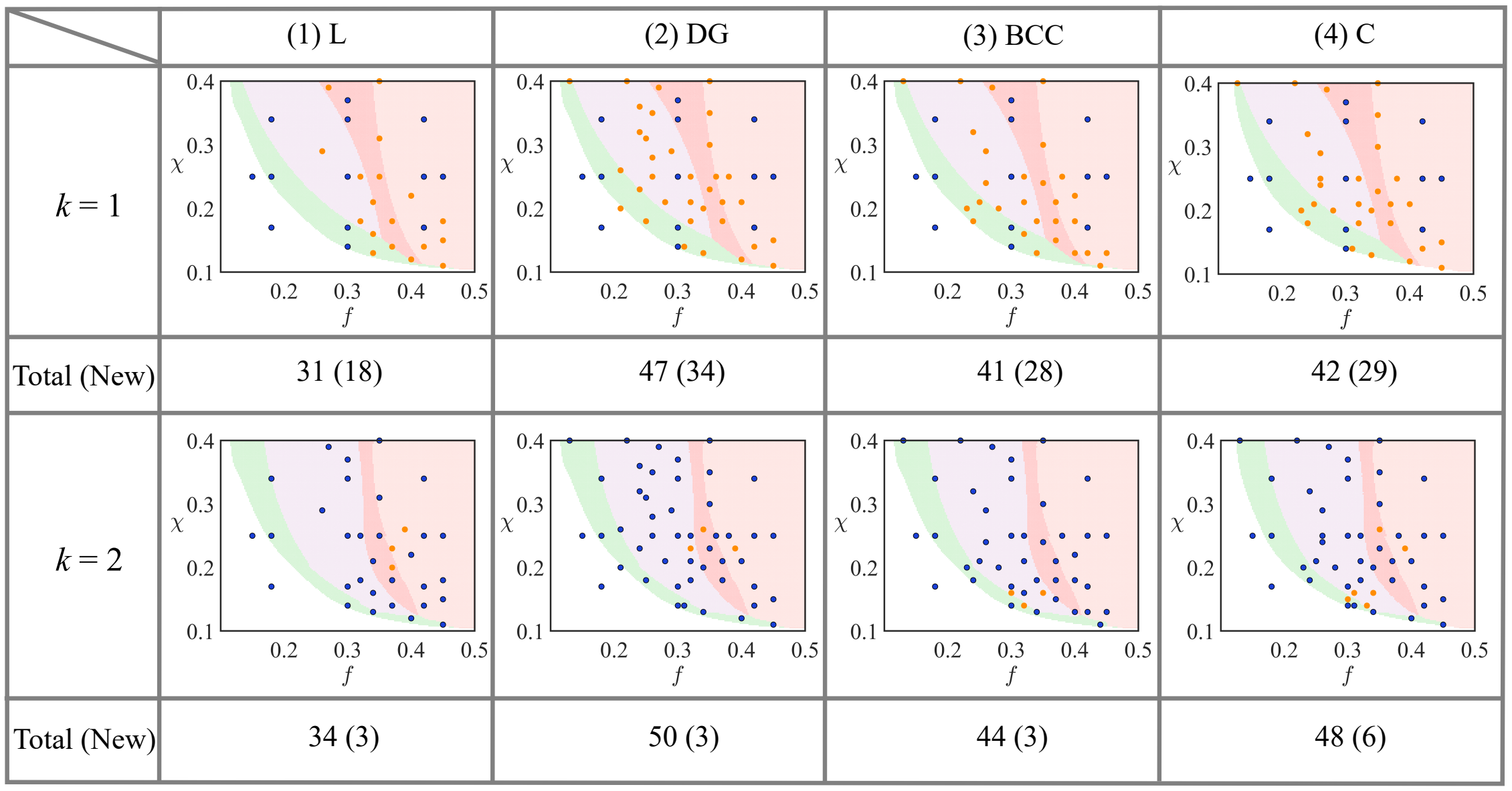}
	\caption{
		Distribution of training sample locations for the four candidate phases of the flexible AB diblock copolymer system at ${k}=1$ (upper row) and ${k}=2$ (lower row). 
		Orange and blue dots indicate the newly added and previous samples, respectively, where ``Total (New)'' represents the total (newly added) sample counts. Samples used to locate the order-disorder boundary by bisection are neither plotted nor included in the sample counts.}
	\label{fig_AB_sample}
\end{figure}

\section{SCFT Model for TLCMs}
\label{SCFT:TLCMs}
We consider an incompressible melt consisting of $n$ TLCMs in a volume $V$.
Each TLCM, with a degree of polymerization $N$, consists of five blocks constructed from three chemically distinct monomers ($A,\, B,\, \scrigid$), as shown schematically in Figure~\ref{fig_phase_diagram_T}\,(a).
The volume fraction of $i$-blocks is denoted by $f_{i}$, where $i=A_{1},\, A_{2},\, B,\, \scrigid_{1},\,\scrigid_{2}$. It is noted that $f_{A_{1}}+f_{A_{2}}+f_{B}+f_{\scrigid_{1}}+f_{\scrigid_{2}}=1$.
$\scinterval_{A}=\scinterval_{A_{1}}\cup \scinterval_{A_{2}}=[0,f_{A_{1}}]\cup [0,f_{A_{2}}]$, $\scinterval_{B}=[0,f_{B}]$, and $\scinterval_{\scrigid}= \scinterval_{\scrigid_{1}}\cup \scinterval_{\scrigid_{2}}= [f_{A_{1}}, f_{A_{1}}+f_{\scrigid_{1}}]\cup [f_{A_{2}}, f_{A_{2}}+f_{\scrigid_{2}}]$, which specifies the position of the $s$-th monomer in the $\scidx$-block.
The statistical segment length of monomers $\scidx$ is denoted by $b_{\scidx}$, where $\scidx \in \{A,\,B,\, \scrigid \}$. 
The flexible $A_{1}$, $A_{2}$, and $B$ blocks are described using the Gaussian chain model, whereas the rigid $\scrigid_{1}$ and $ \scrigid_{2}$ blocks are described using the wormlike chain model.

The free energy per chain in the unit of thermal energy $k_{\mathrm{B}}T$ at temperature $T$, where $k_{\mathrm{B}}$ is the Boltzmann constant, can be expressed as,
\begin{equation}
	\begin{split}
			\frac{F}{nk_{\mathrm{B}}T}=&\frac{1}{V}\int_{}	\big(\frac{1}{4N\zeta_{1}}\mu_{1}^2(\scx)+\frac{1}{4N\zeta_{2}}\mu_{2}^2(\scx)-\mu_{+}(\scx)\big)~d\scx
			+\frac{1}{2\eta N V}\int_{} \bM(\scx):\bM(\scx)~d\scx
		-\log Q,
		\label{H2}
	\end{split}
\end{equation}
where $\mu_{1}(\scx)$,\, $\mu_{2}(\scx)$ are general ``exchange'' chemical 
potentials of the system, $\mu_{+}(\scx)$ is the ``pressure'' 
chemical potential to ensure the local incompressibility of 
the system, $\bM(\scx)$ is the orientation tension field of 
semi-flexible segments, and $Q$ is the single chain partition function. 
The parameters in Equation~\eqref{H2} are defined by,
\begin{equation}
	\begin{split}
		\zeta_{1}=&\frac{-\scDelta}{4\chi_{AB}},\qquad\qquad \zeta_{2}=\chi_{AB},\\
		\scDelta=&\chi_{AB}^2+\chi_{A\scrigid}^2+\chi_{B\scrigid}^2-2\chi_{AB}\chi_{A\scrigid}\\
		&-2\chi_{AB}\chi_{B\scrigid}-2\chi_{A\scrigid}\chi_{B\scrigid}.
		\nonumber
	\end{split}
\end{equation}

The mean fields $\omega_{\scidx}(\scx)$ ($\scidx\in \{A,\,B,\,\scrigid\}$) are functions of $\mu_{+}(\scx),\,\mu_{1}(\scx),\,\mu_{2}(\scx)$,
\begin{equation}
	\omega_{\scidx}(\scx)=\mu_{+}(\scx)-\sigma_{1\scidx}\mu_{1}(\scx)-\sigma_{2\scidx}\mu_{2}(\scx),
	\label{eq:w}
\end{equation}
where
\begin{equation}
	\begin{split}
		\sigma_{1A}=&\frac{1}{3},\quad\sigma_{1\scrigid}=-\frac{2}{3},\quad\sigma_{1B}=\frac{1}{3},\\
		\sigma_{2A}=&\frac{1+\sccoef}{3},\quad\sigma_{2\scrigid}=\frac{1-2\sccoef}{3},\quad\sigma_{2B}=\frac{\sccoef-2}{3}, \\
		\sccoef=&\frac{\chi_{AB}+\chi_{A\scrigid}-\chi_{B\scrigid}}{2\chi_{AB}}.
		\nonumber
	\end{split}
\end{equation}

The single chain partition function $Q$ is determined by,
\begin{equation}
	Q=\frac{1}{V}\int q_{B}(\scx,s)q^{\dagger}_{B}(\scx,s)~d\scx,\quad s\in \scinterval_{B},
	\label{eq:Q}
\end{equation}
where the flexible forward propagator $q_{B}(\scx,s)$ describes the 
probability of finding the $s$-th segment at a spatial position 
$\scx$ ranging from $s=0$ to $s=f_{B}$ under the mean field $\omega_{B}(\scx)$.
Similarly, the flexible backward propagator $q_{B}^{\dagger}(\scx,s)$ represents the 
probability from $s=f_{B}$ to $s=0$. 
Both the $q_{B}(\scx,s)$ and $q_{B}^{\dagger}(\scx,s)$ satisfy the MDEs,
\begin{equation}
	\begin{split}
		\frac{\partial}{\partial s}q_{B}(\scx,s)=&\nabla_{\scx}^2q_{B}(\scx,s)-\omega_{B}(\scx)q_{B}(\scx,s),\\
		q_{B}(\scx,0)=&1,\quad s\in \scinterval_{B},
	\end{split}
	\label{model:coilPDEB}
\end{equation}
\begin{equation}
	\begin{split}
		-\frac{\partial}{\partial s}q_{B}^\dagger(\scx,s)=&\nabla_{\scx}^2q_{B}^\dagger(\scx,s)-\omega_{B}(\scx)q_{B}^\dagger(\scx,s),\\
		q_{B}^\dagger(\scx,f_B)=&\int q_{\scrigid_1}(\scx,\bu,f_{A_{1}}+f_{\scrigid_{1}})q_{\scrigid_2}(\scx,\bu,f_{A_{2}}+f_{\scrigid_{2}})~d\bu,\quad s\in \scinterval_{B}.\\
	\end{split}
	\label{model:coilPDEplusB}
\end{equation}

The propagators $q_{A_{1}}(\scx,s)$, $q_{A_{2}}(\scx,s)$,
$q^{\dagger}_{A_{1}}(\scx,s)$, and $q^{\dagger}_{A_{2}}(\scx,s)$
of flexible $A_{1}$ and $A_{2}$ blocks satisfy similar MDEs,
\begin{equation}
	\begin{split}
		\frac{\partial}{\partial s}q_{A_{1}}(\scx,s)&=\sceps^2\nabla_{\scx}^2q_{A_1}(\scx,s)-\omega_{A}(\scx)q_{A_1}(\scx,s),\\
		q_{A_{1}}(\scx,0)&=1,\quad s \in \scinterval_{A_{1}},
	\end{split}
	\label{model:coilPDEA1}
\end{equation}

\begin{equation}
	\begin{split}
		-\frac{\partial}{\partial s}q_{A_{1}}^\dagger(\scx,s)=&\sceps^2\nabla_{\scx}^2q_{A_{1}}^\dagger(\scx,s)-\omega_{A}(\scx)q_{A_{1}}^\dagger(\scx,s),\\
		q_{A_{1}}^\dagger(\scx,f_{A_1})=&\int q_{\scrigid_1}^\dagger(\scx,\bu,f_{A_{1}})~d\bu,\quad s \in \scinterval_{A_{1}},
	\end{split}
	\label{model:coilPDEplusA1}
\end{equation}

\begin{equation}
	\begin{split}
		\frac{\partial}{\partial s}q_{A_{2}}(\scx,s)&=\sceps^2\nabla_{\scx}^2q_{A_2}(\scx,s)-\omega_{A}(\scx)q_{A_2}(\scx,s),\\
		q_{A_{2}}(\scx,0)&=1,\quad s \in \scinterval_{A_{2}},
	\end{split}
	\label{model:coilPDEA2}
\end{equation}

\begin{equation}
	\begin{split}
		-\frac{\partial}{\partial s}q_{A_{2}}^\dagger(\scx,s)=&\sceps^2\nabla_{\scx}^2q_{A_{2}}^\dagger(\scx,s)-\omega_{A}(\scx)q_{A_{2}}^\dagger(\scx,s),\\
		q_{A_{2}}^\dagger(\scx,f_{A_2})=&\int q_{\scrigid_2}^\dagger(\scx,\bu,f_{A_{2}})~d\bu,\quad s \in \scinterval_{A_{2}},
	\end{split}
	\label{model:coilPDEplusA2}
\end{equation}
where $\sceps=b_{A}/b_{B}$ measures the conformational asymmetry ratio of components $A$ and $B$ statistical segment lengths.

The forward propagator $q_{\scrigid_{j}}(\scx,\bu,s)$ ($j = 1,\,2$) of the semi-flexible block represents the probability of finding the $s$-th segment, from the endpoint $s=f_{A_j}$ to $s=f_{A_j}+f_{\scrigid_{j}}$ at spatial position $\scx$ with orientation $\bu$ under the mean field $\omega_{\scrigid}$. These propagators satisfy the ``convection diffusion'' equations,

\begin{equation}
	\begin{split}
		\frac{\partial}{\partial s}q_{\scrigid_1}(\scx,\bu,s)=&-\beta\bu\cdot\nabla_{\scx}q_{\scrigid_1}(\scx,\bu,s)
		-\Gamma(\scx,\bu)q_{\scrigid_1}(\scx,\bu,s)+\frac{1}{2\lambda}\nabla_{\bu}^2q_{\scrigid_1}(\scx,\bu,s),\\
		q_{\scrigid_1}(\scx,\bu,f_{A_{1}})=&\frac{q_{A_1}(\scx,f_{A_{1}})}{2\pi},\quad s\in \scinterval_{\scrigid_{1}}, 
	\end{split}
	\label{model:rodPDER1}
\end{equation}
\begin{equation}
	\begin{split}
		\frac{\partial}{\partial s}q_{\scrigid_2}(\scx,\bu,s)=&\beta\bu\cdot\nabla_{\scx}q_{\scrigid_2}(\scx,\bu,s)
		-\Gamma(\scx,\bu)q_{\scrigid_2}(\scx,\bu,s)+\frac{1}{2\lambda}\nabla_{\bu}^2q_{\scrigid_2}(\scx,\bu,s),\\
		q_{\scrigid_2}(\scx,\bu,f_{A_{2}})=&\frac{q_{A_2}(\scx,f_{A_{2}})}{2\pi},\quad s\in \scinterval_{\scrigid_{2}}, 
	\end{split}
	\label{model:rodPDER2}
\end{equation}
where $\Gamma(\scx,\bu)=\omega_{\scrigid}(\scx)-\bM(\scx):(\bu\bu-\frac{1}{2}\bI)$ is a field depending on $\scx$ and $\bu$, and
$\beta=(b_{\scrigid}/b_{B})(6N)^{1/2}$ is the aspect ratio of the rods.
Similarly, backward propagators of the semi-flexible blocks $\scrigid_{1}$ and $\scrigid_{2}$ can be written as,
\begin{equation}
	\begin{split}
	-	\frac{\partial}{\partial s}q_{\scrigid_1}^\dagger(\scx,\bu,s)=&\beta\bu\cdot\nabla_{\scx}q_{\scrigid_1}^\dagger(\scx,\bu,s)
		-\Gamma(\scx,\bu)q_{\scrigid_1}^\dagger(\scx,\bu,s)
		+\frac{1}{2\lambda}\nabla_{\bu}^2q_{\scrigid_1}^\dagger(\scx,\bu,s),\\
		 q^{\dagger}_{\scrigid_{1}}(\scx,\bu,f_{A_{1}}+f_{R_{1}}) = 
			&\frac{q_{B}(\scx,f_{B})q_{\scrigid_{2}}(\scx,\bu,f_{A_{2}}+f_{\scrigid_{2}})}{2\pi},\quad s\in \scinterval_{\scrigid_{1}},
	\end{split}
	\label{model:rodPDEplusR1}
\end{equation}

\begin{equation}
	\begin{split}
		-\frac{\partial}{\partial s}q_{\scrigid_2}^\dagger(\scx,\bu,s)=&-\beta\bu\cdot\nabla_{\scx}q_{\scrigid_2}^\dagger(\scx,\bu,s)
		-\Gamma(\scx,\bu)q_{\scrigid_2}^\dagger(\scx,\bu,s)
		+\frac{1}{2\lambda}\nabla_{\bu}^2q_{\scrigid_2}^\dagger(\scx,\bu,s),\\
		q^{\dagger}_{\scrigid_{2}}(\scx,\bu,f_{A_{2}}+f_{R_{2}}) = 
		&\frac{q_{B}(\scx,f_{B})q_{\scrigid_{1}}(\scx,\bu,f_{A_{1}}+f_{\scrigid_{1}})}{2\pi},\quad s\in \scinterval_{\scrigid_{2}}.
	\end{split}
	\label{model:rodPDEplusR2}
\end{equation}

The SCFT equations obtained from the first-order variational derivative of the free energy with respect to the field function are
\begin{equation}
	\begin{split}
		&\scdens_{A}(\scx)+\scdens_{B}(\scx)+\scdens_{\scrigid}(\scx)-1=0,\\
		&\frac{1}{2N\zeta_{1}}\mu_{1}(\scx)-\sigma_{1A}\scdens_{A}(\scx)-\sigma_{1\scrigid}\scdens_{\scrigid}(\scx)-\sigma_{1B}\scdens_{B}(\scx)=0,\\
		&\frac{1}{2N\zeta_{2}}\mu_{2}(\scx)-\sigma_{2A}\scdens_{A}(\scx)-\sigma_{2\scrigid}\scdens_{\scrigid}(\scx)-\sigma_{2B}\scdens_{B}(\scx)=0,\\
		&\frac{1}{\eta N}\bM(\scx)-\bS(\scx)=0,
		\label{eq:mu}
	\end{split}
\end{equation}

\begin{equation}
	\begin{split}
		\scdens_{A}(\scx)=&\frac{1}{Q}\bigg(\int_{\scinterval_{A_1}}q_{A_{1}}(\scx,s)q^{\dagger}_{A_{1}}(\scx,s)~ds
		+\int_{\scinterval_{A_2}}q_{A_{2}}(\scx,s) q^{\dagger}_{A_{2}}(\scx,s)~ds \bigg),
	\end{split}
\end{equation}

\begin{equation}
	\scdens_{B}(\scx)=\frac{1}{Q}\int_{\scinterval_{B}} q_{B}(\scx,s)q_{B}^\dagger(\scx,s)~ds,
\end{equation}

\begin{equation}
	\begin{split}
		\scdens_{\scrigid}(\scx)=&\frac{2\pi}{Q}\bigg(\int_{ \scinterval_{\scrigid_{1}}}\int 
		q_{\scrigid_1}(\scx,\bu,s)q_{\scrigid_1}^\dagger(\scx,\bu,s)~d\bu\,ds
		+\int_{ \scinterval_{\scrigid_{2}}}\int q_{\scrigid_2}(\scx,\bu,s)q_{\scrigid_2}^\dagger(\scx,\bu,s)~d\bu\,ds\bigg),
	\end{split}
\end{equation}

\begin{equation}
	\begin{split}
		\bS(\scx)=&\frac{2\pi}{Q}\bigg(\int_{\scinterval_{\scrigid_1}}\int q_{\scrigid_1}(\scx,\bu,s)\big(\bu\bu-\frac{1}{2}\bI\big)q_{\scrigid_1}^\dagger(\scx,\bu,s)~d\bu\,ds
		+\int_{\scinterval_{\scrigid_{2}}}\int q_{\scrigid_2}(\scx,\bu,s)\big(\bu\bu-\frac{1}{2}\bI\big)q_{\scrigid_2}^\dagger(\scx,\bu,s)~d\bu\,ds\bigg),
	\end{split}
\end{equation}
where $\scdens_{\scidx}(\scx)$ ($\scidx\in \{A,\,B,\,\scrigid\}$) and $\bS(\scx)$ are the monomer density of the $\scidx$-block and
the orientational order parameter, respectively.

We employ the fourth-order backward differentiation~\cite{cochran2006stability} and fourth-order Runge-Kutta methods~\cite{butcher2003numerical} to solve the flexible and semiflexible propagator equations, respectively. 
Since this work considers two-dimensional periodic structures, periodic boundary conditions are imposed in space, and the orientation variable is restricted to the unit circle. 
The pseudo-spectral method is used to treat both spatial and orientational variables~\cite{tzeremes2002efficient,rasmussen2002improved,jiang2010spectral}.
An accelerated hybrid scheme that combines alternate iteration and conjugate gradient methods is utilized to 
search for the equilibrium states~\cite{liang2015efficient} and optimize the computational box.
Details of the SCFT calculations and parameter settings have been reported previously~\cite{he2024theory}.

\section{Supplementary Results for TLCMs}
\label{SI:TLCMs}

$\bullet$ \textbf{Local Surrogate Model Updates within Sensitive Parameter Subregions}

\begin{figure}[H]
	\centering
	\includegraphics[width=0.70\linewidth]{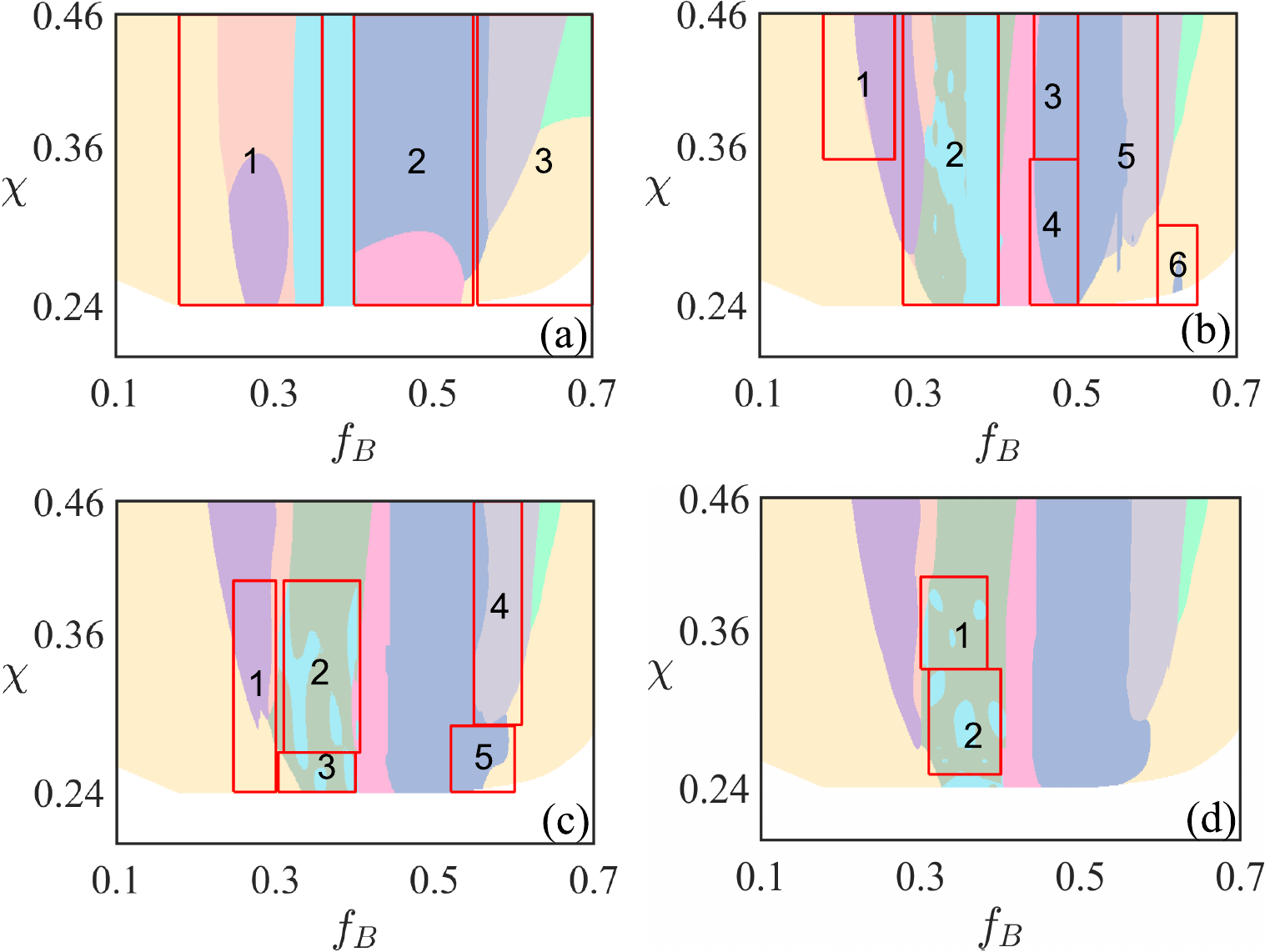}
	\caption{ 
		Red rectangles indicate the sensitive parameter subregions identified during phase diagram updates for the TLCM system using the AMFK method, with numbers denoting their indices. (a)  $k=1$; (b) $k=2$;
		(c) $k=3$; (d) $k=4$.
	}
	\label{T_localarea}
\end{figure}

For the TLCM system, the sensitive parameter subregions identified during phase diagram updates are highlighted by red rectangles in Figure~\ref{T_localarea}. The local surrogate model update criterion determines which candidate phases need their surrogate models updated in each subregion. These subregions are identified based on phase boundary information at $k=1$ and the local smoothness of the phase boundaries at $k=2,\,3,\,4$.
At $k=1$, three sensitive parameter subregions are identified. The free energy surrogate models are updated for Tri, Sme, D-Pen, Squ, and Dia in subregion 1; Squ, Pen, Hex, and Dia in subregion 2; and Hex, $\mathrm{Hex}{8}$, $\mathrm{Hex}{10}$, and Sme in subregion 3 (Figure~\ref{T_localarea}\,(a)).
At $k=2$, six sensitive parameter subregions are identified. The free energy surrogate models are updated for Sme, Hex, and D-Pen in subregion 1; Sme, Tri, D-Pen, Squ, and Dia in subregion 2; Pen and Hex in subregions 3 and 4; Pen, Sme, and $\mathrm{Hex}_{8}$ in subregion 5; and Sme and Hex in subregion 6 (Figure~\ref{T_localarea}\,(b)).
At $k=3$, five sensitive parameter subregions are identified. The free energy surrogate models are updated for Squ, Dia, D-Pen, Tri, and Sme in subregion 1; Squ, Dia, and D-Pen in subregion 2; Squ and Dia in subregion 3; $\mathrm{Hex}_{8}$ and Hex in subregion 4; and Sme and Hex in subregion 5 (Figure~\ref{T_localarea}\,(c)).
At $k=4$, two sensitive parameter subregions are identified, and the free energy surrogate models for Squ and Dia are updated in both (Figure~\ref{T_localarea}\,(d)).

\begin{table}[H]
	\centering
	\caption{
Number of new SCFT samples required for each candidate phase (the number of converged SCFT solutions) and phase label change rate $\Delta_k$ at each AMFK iteration for the TLCM system. The counts at $k=0$ correspond to initialization, whereas those at $k\geq1$ correspond to samples added during that iteration. The last column reports the number of additional SCFT samples used for local correction based on the AMFK-predicted Dia-Squ phase boundary.
	}
	\label{table_T_sample}
	\begin{tabular}{lcccccc}
		\toprule
		Phase
		& $k=0$
		& $k=1$
		& $k=2$
		& $k=3$
		& $k=4$ 
		& \makecell{Additional local\\correction}\\
		\midrule
		Squ        & 14 (6)  & 39 (22) & 19 (12) & 17 (14) & 12 (12) & 16 (16) \\
		Sme        & 31 (25) & 17 (17) & 21 (21) & 16 (16) & 0 (0) & 0 (0)   \\
		Tri        & 14 (6)  & 8 (5)   & 17 (14) & 7 (6)   & 0 (0) & 0 (0)   \\
		Hex        & 16 (6)  & 26 (15) & 26 (20) & 18 (11) & 0 (0) & 0 (0)  \\
		Pen        & 18 (10)  & 10 (5)  & 14 (12) & 6 (0)   & 0 (0) & 0 (0)  \\
		Hex$_{8}$  & 15 (6)  & 4 (1)   & 8 (5)   & 5 (5)   & 0 (0) & 0 (0)  \\
		D-Pen      & 14 (6)  & 26 (17) & 11 (7)  & 11 (8)  & 0 (0) & 0 (0)  \\
		Dia        & 15 (6)   & 36 (24) & 17 (12) & 17 (14) & 12 (12) & 18 (18) \\
		Hex$_{10}$ & 19 (6)  & 4 (1)   & 0 (0)   & 0 (0)   & 0 (0) & 0 (0)  \\
		\midrule
		Total      & 156 (77) & 170 (107) & 133 (103) & 97 (74) & 24 (24) & 34 (34) \\
		$\Delta_k$ & & 32.00\% & 13.33\% & 6.84\% & 2.28\% &     \\
		\bottomrule
	\end{tabular}
\end{table}

\begin{figure}[htbp]
    \centering
    \includegraphics[width=0.75\textwidth]{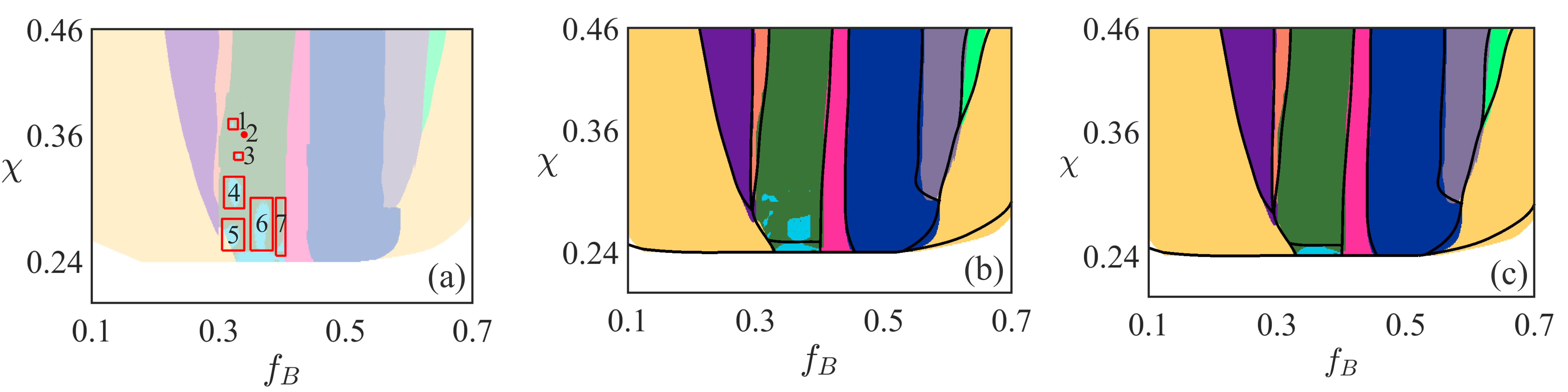}
    \caption{
    Local refinement of the TLCM phase diagram using AMFK. (a) Sensitive parameter subregions selected from Figure~\ref{fig_phase_diagram_T}\,(f), marked by red rectangles. (b) Phase diagram updated using SCFT calculations at all remaining unsampled points on the original background grid within these subregions. (c) Phase diagram obtained by continuing AMFK updates after refining the background grid within the selected subregions to  $\Delta\chi=0.005$ and $\Delta f_B=0.005$. The entire refinement process requires $312$ additional SCFT samples. Black solid lines indicate the reference phase boundaries obtained from uniform grid SCFT calculations.}
    \label{fig:comparison}
\end{figure}

\clearpage
\printbibliography

\end{refsection}
\end{document}